\pdfoutput=1
\documentclass[%
 reprint,
 amsmath,amssymb,
 aip,pop,
 floatfix,
]{revtex4-2}

\usepackage{graphicx}
\usepackage{bm}
\usepackage{hyperref}
\usepackage{xcolor}
\usepackage[normalem]{ulem}

\newif\ifmarkup \markupfalse
\ifmarkup
  
  \newcommand{\del}[1]{\sout{#1}}
  \newcommand{\note}[2][]{{\color{red}#2}}
  \newcommand{\reply}[2][]{{\color{teal}[Reply]~#2}}
  \newcommand{\memo}[2][]{{\color{teal}[Comment]~#2}}
\else
  
  \newcommand{\del}[1]{}
  \newcommand{\note}[2][]{}
  \newcommand{\reply}[2][]{}
  \newcommand{\memo}[2][]{}
\fi

\newcommand{\gkeyll}{\textsc{gkeyll}}

\begin{document}
\raggedbottom
\renewcommand{\topfraction}{0.9}
\renewcommand{\bottomfraction}{0.8}
\renewcommand{\textfraction}{0.07}
\renewcommand{\floatpagefraction}{0.6}
\setcounter{topnumber}{2}
\setcounter{bottomnumber}{2}
\setcounter{totalnumber}{4}
\makeatletter
\setlength{\@fptop}{0pt}
\setlength{\@fpsep}{\floatsep}
\setlength{\@fpbot}{0pt plus 1fil}
\setlength{\@dblfptop}{0pt}
\setlength{\@dblfpsep}{\dblfloatsep}
\setlength{\@dblfpbot}{0pt plus 1fil}
\makeatother

\preprint{}

\title[Linear response of machine learning closures]{%
Linear Response of Machine Learning Closures
for Vlasov--Poisson System}

\author{Mei Kanda}
 \email{mkanda@eps.s.u-tokyo.ac.jp}
\author{Takanobu Amano}
 \affiliation{Department of Earth and Planetary Science, The University of Tokyo, Tokyo 113-0033, Japan}

\begin{abstract}

Machine learning (ML) closures trained on kinetic simulations can introduce kinetic effects, such as
Landau damping, into fluid models of collisionless plasmas. They have mainly been validated only at
the states that kinetic simulations visit. Here we introduce the operator test that allows us to evaluate
the linear response of an ML closure at any chosen state and compare the eigenvalues and
eigenvectors of the resulting linearized operator with kinetic theory.
We apply it to a heat-flux closure
predicted by a Fourier neural operator (FNO) in a three-moment model of one-dimensional, linear,
electrostatic Landau damping in the Vlasov--Poisson system.
The FNO closure agrees on average with kinetic theory when the perturbation lies in the plane
spanned by the pair of kinetic Langmuir eigenmodes.
In contrast, even a modest component orthogonal to this plane, which we call the entropy part,
results in a significant error in the rate of Landau damping.
This error appears even where the closed fluid system reproduces the kinetic electric field.
We argue that the decay of the entropy part via phase mixing in the kinetic system
cannot be represented by any eigenmode of a fluid model with a finite number of moments.
The failure of the closure is therefore attributed to the difficulty in reproducing phase mixing.
Since phase mixing is an intrinsic property of collisionless plasmas,
we expect the problem to be generic, restricted neither to this particular ML closure
nor to the Vlasov--Poisson system.
\end{abstract}


\maketitle

\section{Introduction}
\label{sec:intro}

Many plasmas in space are collisionless, which means that the particles rarely collide
on the scales of interest. In such a collisionless plasma,
small-scale kinetic physics may shape even the large-scale dynamics.
Magnetic reconnection is one example in which kinetic physics is essential to the
global dynamics, as in solar flares, magnetospheric substorms, and angular momentum
transport in collisionless accretion disks around black holes.
Because a kinetic simulation must resolve the particle dynamics in velocity space,
its computational cost is prohibitive for a system of macroscopic size.
A fluid model such as magnetohydrodynamics (MHD) is
far less expensive because it evolves only a few velocity moments, but it omits
the collisionless interaction between waves and particles entirely.
An extended fluid model that approximately retains this interaction is desirable
for the global modeling of macroscopic systems in the collisionless regime,
because such a model may serve as an intermediate between the kinetic and fluid descriptions.

However, every fluid model must close its
equations. The equation for each velocity moment of the Vlasov equation contains the next
higher moment, and a finite set of moment equations thus never closes. A relation
that expresses this next moment in terms of the known moments is called a
closure, and the task of finding one is the closure problem. To capture kinetic effects,
a collisionless closure model must restore information that is lost by averaging
over velocity space. One such effect is Landau damping, in which a wave loses energy,
without collisions, to the particles that travel near its phase speed.

\citeauthor{hammett1990closure}\cite{hammett1990closure,hammett1992fluid}
proposed a model, now known as the Landau closure,
that approximately includes the effect of Landau resonance
in a fluid model. They considered
a small electrostatic perturbation of a collisionless, nearly Maxwellian plasma,
and determined the closure by requiring that the fluid model reproduce the
kinetic response.
In the simplest three-moment model, which we call the Hammett--Perkins (HP) closure,
the heat flux responds linearly to the temperature perturbation
in wavenumber space. The same idea, choosing a closure such that
the linear response of the fluid model approximates the kinetic one,
has been extended to include Landau resonance in anisotropic MHD
and its extension with the finite Larmor radius correction \cite{snyder1997landau,goswami2005landau}.
The same approach has also been applied to cyclotron resonance for Alfv\'enic fluctuations in magnetized plasmas
\cite{jikei2021nonlocal,jikei2022critical}. A detailed review
of this topic is given by \citeauthor{hunana2019introductory}
\cite{hunana2019introductory,hunana2019kinetic}.
Numerical simulations using fluid models with Landau-type closures
have been performed for various applications
\cite{sharma2006shearing,wang2015comparison,ng2017simulations,dong2019global}.

The analytic Landau closure is limited to small-amplitude perturbations
where the linear theory applies. In addition, the closure must be rederived
whenever the assumptions change.
These limitations motivate the use of machine learning (ML) approaches to search for
a closure that holds without them.
ML methods have been used to reproduce known closures
\cite{ma2020machine,maulik2020neural} and to learn new ones from kinetic
simulations of Vlasov--Poisson plasmas
\cite{cheng2023data,qin2023data,barbour2025machine,ingelsten2025data}
(see \citet{burles2026machine} for a review).
Because an ML closure, typically predicted by a neural network, is fitted to,
or trained on, kinetic simulation data, no assumption about the form of the
response is imposed on the closure.
Its range of validity is instead determined by its training data.
Several studies of ML closures have used
the Fourier neural operator (FNO) \cite{li2021fourier},
which learns a map between function spaces and is therefore well suited
to the closure problem.
\citet{wei2023closure} used an FNO to predict the heat flux from the electron
density. A later study by \citet{huang2025learning} constructed a closure
that predicts the gradient of the heat flux from the lower-order moments
and found that the closed fluid equations with the ML closure can
reproduce the kinetic simulation results even in the nonlinear regime.
More extensive performance tests \cite{jess2026properties} and
an extension to a non-instantaneous (or non-Markovian) closure \cite{burles2026neural} have been
reported.

However, it remains an open question whether such an ML closure has learned the physics
of the plasma or only the states that its data contain.
Previous studies have tested the closure against kinetic data of the kind it was trained on,
mainly by comparing the electric field of the closed system with that of the kinetic
simulation. We call this comparison the trajectory test.
It has been reported that a small error in the heat flux does not
guarantee an accurate closed simulation \cite{jess2026properties}.
In contrast, \citet{burles2026neural} found that the closed simulation
can be accurate without matching the kinetic heat flux pointwise.
There has not been a well-established validation method to test whether
an ML closure has learned the underlying physics.

Here we introduce the operator test, a test of the local response of the
closure (Sec.~\ref{subsec:linear}) in the linear regime.
 We restrict the analysis to the linear regime for two reasons. First, a
closure that is valid in the nonlinear regime must also be valid at small
amplitude, where the response is linear.
Second, the linear regime is the only regime with an exact kinetic reference.
We develop a method to construct the linearized operator of the system closed by
an ML closure that has no explicit formula. The operator can then be
diagonalized to obtain the eigenvalues and eigenvectors at a chosen state.
At any state, including states that the closure was not trained on,
the operator test therefore provides the real and imaginary parts
of the frequency of each mode, together with the corresponding eigenmode structure.
For the Langmuir modes, these quantities can be compared with kinetic theory.
Our results indicate that the closure does not reproduce the linear kinetic theory
when the perturbation cannot be expressed as a linear superposition of
the kinetic eigenmodes.
 In the Vlasov--Poisson system studied here, these eigenmodes
are the pair of Langmuir waves. We call the remaining part of the perturbation the entropy part.
In the kinetic system, this part should decay through phase mixing.
We argue that this failure arises from a fundamental difficulty
that a fluid model with a finite number of moments has
in reproducing phase mixing.

This paper is organized as follows. Section \ref{sec:background}
introduces the basic concepts and the underlying theory.
Section \ref{sec:methods} describes the training data
and the ML closure used in this study. The same section describes the operator test
together with the more conventional trajectory test.
Section \ref{sec:results} presents the main results, which
indicate that the ML closure reproduces the kinetic response, on average over the phase of the state,
when the entropy part of the perturbation is negligible.
In Section \ref{sec:discussion}, we discuss the importance
of the operator test and the reason why the ML closure does not reproduce
the kinetic response associated with the entropy part.
This reason suggests a possible direction for future work.
 Finally, Section \ref{sec:conclusion}
concludes the paper.
\section{Theory}
\label{sec:background}

\subsection{Vlasov--Poisson and the three-moment equations}
\label{subsec:vlasov}

We consider a homogeneous, one-dimensional plasma in which only the electrons
evolve and the ions form a fixed neutralizing background. We normalize time by the inverse electron plasma
frequency $\omega_{pe}^{-1}$, length by the Debye length
$\lambda_D = v_{te}/\omega_{pe}$ and velocity by the electron thermal speed
$v_{te}$. The symbols $t$, $x$ and $v$ denote the normalized variables. In
these units the electron distribution function $f(x, v, t)$, the phase space
density of electrons at position $x$ and velocity $v$, obeys the Vlasov--Poisson
system, which describes a plasma without collisions
\begin{equation}
\frac{\partial f}{\partial t} + v\,\frac{\partial f}{\partial x} - E\,\frac{\partial f}{\partial v} = 0,
\qquad
\frac{\partial E}{\partial x} = 1 - n.
\label{eq:vlasov}
\end{equation}
Its velocity moments, the density $n$, the flow velocity $u$, the pressure $p$
and the heat flux $q$, are defined by $n = \int f \,dv$,
$u = 1 / n \int v f \,dv$, $p = \int (v-u)^2 f \,dv$ and
$q = \int (v-u)^3 f \,dv$.
Integrating the Vlasov equation over velocity after multiplication by $1$, $v$ or $v^2$,
we obtain the continuity, momentum and pressure equations,
\begin{align}
&\frac{\partial n}{\partial t} + \frac{\partial (nu)}{\partial x} = 0, \nonumber \\
&\frac{\partial (nu)}{\partial t} + \frac{\partial (nu^2 + p)}{\partial x} = -nE \nonumber, \\
&\frac{\partial p}{\partial t} + u\,\frac{\partial p}{\partial x} + 3p\,\frac{\partial u}{\partial x} + \frac{\partial q}{\partial x} = 0.
\label{eq:fluid}
\end{align}
The pressure equation involves the next higher moment, the heat flux $q$, which the
closure must provide.

In this study, we consider only instantaneous closures, which express the heat flux in terms of the
lower-order moments at the same time.
However, we do not assume that they are local in
space, and the heat flux at one position may depend on the lower-order moments
at any other position.

\subsection{Linearized three-moment fluid system}
\label{subsec:linear}

We consider small-amplitude perturbations, for which kinetic theory provides an
analytic dispersion relation as a reference.
We linearize the moment equations about the uniform Maxwellian equilibrium $n = p = 1$, $u = 0$. We
write each moment as its equilibrium value plus one Fourier mode of wavenumber
$k$, that is,
$n = 1 + 2\,\mathrm{Re}[n_k e^{ikx}]$, $u = 2\,\mathrm{Re}[u_k e^{ikx}]$,
$p = 1 + 2\,\mathrm{Re}[p_k e^{ikx}]$ and $q = 2\,\mathrm{Re}[q_k e^{ikx}]$.
Here each complex amplitude, such as $n_k$, contains the magnitude and the phase of
one perturbation.
Eliminating the electric field with Poisson's equation $E_k = i n_k/k$,
we write the linearized form of Eq.~(\ref{eq:fluid}) as
\begin{align}
\frac{d\mathbf{y}}{dt} &= \mathbf{L}_{ad}\,\mathbf{y} + \mathcal{F}(\mathbf{y}),
\label{eq:three-moment}
\end{align}
where
\begin{align}
\mathbf{L}_{ad} &\equiv -ik
\begin{pmatrix}
0 & 1 & 0 \\
1/k^2 & 0 & 1 \\
0 & 3 & 0
\end{pmatrix},
\quad
\mathcal{F}(\mathbf{y}) \equiv
\begin{pmatrix} 0 \\ 0 \\ -ik\,q_k(\mathbf{y}) \end{pmatrix}.
\label{eq:Lad}
\end{align}
We call $\mathbf{y} \equiv (n_k, u_k, p_k)^T$ the perturbation state, or simply the state.
The closure enters only through $\mathcal{F}(\mathbf{y})$, in the third row, which is the
pressure equation. With $q_k = 0$ the operator of the system is therefore
$\mathbf{L}_{ad}$, the adiabatic operator, which describes a fluid that carries
no heat flux.
We have assumed that the heat flux $q_k = q_k (\mathbf{y})$ depends only on
the three moments at the same wavenumber $k$.
This assumption is reasonable in the linear approximation, in which different Fourier modes decouple.
Equation~(\ref{eq:three-moment}) is used for the trajectory test
(Secs.~\ref{subsec:time-dependent} and \ref{subsec:res-trajectory}).

If the closure is linear with respect to the perturbation state $\mathbf{y}$,
the operator of the system, which may be written as
$\mathbf{L}_{ad} + \partial\mathcal{F}/\partial\mathbf{y}$, is
independent of $\mathbf{y}$. The operator then fully describes the three-moment fluid system.
However, a closure obtained from ML is in general not a linear map of the state.
Therefore, we linearize the closure at a state $\mathbf{y}_0$ to obtain the linearized operator
$\mathbf{L} = \mathbf{L}_{ad} + \partial\mathcal{F}/\partial\mathbf{y}|_{\mathbf{y} = \mathbf{y}_0}$
with
\begin{equation}
\left.
\frac{\partial\mathcal{F}}{\partial\mathbf{y}}
\right\rvert_{\mathbf{y} = \mathbf{y}_0} =
\begin{pmatrix}
0 & 0 & 0 \\
0 & 0 & 0 \\
-ik\,\dfrac{\partial q_k}{\partial n_k} & -ik\,\dfrac{\partial q_k}{\partial u_k} & -ik\,\dfrac{\partial q_k}{\partial p_k}
\end{pmatrix},
\label{eq:dFdy}
\end{equation}
where $\partial q_k/\partial n_k$, $\partial q_k/\partial u_k$ and $\partial q_k/\partial p_k$ are the derivatives of
$q_k$ with respect to $n_k$, $u_k$ and $p_k$, respectively, evaluated at $\mathbf{y}_0$.
We call $\partial\mathcal{F}/\partial\mathbf{y}$ at $\mathbf{y}_0$ the local response of the closure at $\mathbf{y}_0$.

A small change of the state near $\mathbf{y}_0$ then evolves as
\begin{equation}
\frac{d\,\delta\mathbf{y}}{dt} = \mathbf{L}\,\delta\mathbf{y}
\label{eq:local}
\end{equation}
over times short compared with the time over which the state itself changes.
For a perturbation that varies in time as $e^{-i\omega t}$,
the complex frequency $\omega = \omega_r + i\gamma$, with the real frequency $\omega_r$
and the damping rate $\gamma$, is obtained by solving the eigenvalue problem
of the operator $\mathbf{L}$. Because an ML closure has no analytic form, we evaluate the derivatives of the heat flux
by central differences.
The eigenmode decomposition of the operator $\mathbf{L}$ is
used for the operator test in Secs.~\ref{subsec:operator-state} and \ref{sec:results}.

\subsection{Reference dispersion relations}
\label{subsec:dispersion}

A closure with a known formula has an operator with known eigenvalues, and its
dispersion relation gives a reference for the operator of the ML closure. We consider
three references, the adiabatic fluid ($q = 0$), the HP closure
\cite{hammett1990closure}, and kinetic theory. The HP closure in our normalization is
\begin{equation}
q_k = -i k \chi \left(p_k - n_k\right) = -ik\chi T_k,
\label{eq:hp}
\end{equation}
where $\chi = 2 \sqrt{2/\pi} / |k|$. Formally, the heat flux appears to be
proportional to the spatial derivative of the temperature perturbation
$T_k = p_k - n_k$, but the factor $1/|k|$ makes the closure nonlocal in space.
Setting $\chi = 0$ in the HP closure recovers the standard adiabatic fluid model,
which we call the adiabatic limit.

The adiabatic limit has closed-form roots, because its dispersion relation reduces to
$\omega^3 - (1 + 3k^2)\,\omega = 0$.
 The roots $\omega = \pm\sqrt{1 + 3k^2}$ correspond to
the Langmuir waves, i.e., the electron plasma oscillations propagating in the positive
and negative directions. The HP closure introduces a nonzero damping rate
of the Langmuir waves and thereby models Landau damping. Because the HP closure is an approximation,
its damping rate at $k = 0.5$, for instance, is about 40\% weaker than the kinetic rate
given below.

In addition to the two Langmuir waves, the three-moment system has a third mode, the
entropy mode. Without heat flux, this mode is a static pattern of density and pressure with
no flow, $u_k = 0$, in which the pressure force balances the electric force. Its
frequency is then zero. Because this mode has a density component, it contributes to
$E_k$ together with the Langmuir waves. A closure that
is symmetric in the two propagation directions and conducts heat from hot to cold,
such as the HP closure, causes this pattern to decay without propagating. Its frequency becomes purely imaginary,
$\omega_r = 0$ and $\gamma < 0$.

The kinetic reference is the linear response of the Vlasov--Poisson system itself,
whose dispersion relation is
\begin{equation}
\varepsilon(k, \omega) = 1 + \frac{1}{k^2}\left[\,1 + \zeta Z(\zeta)\,\right] = 0,
\label{eq:dispersion}
\end{equation}
where $Z(\zeta)$ is the plasma dispersion function with the argument
$\zeta = \omega/(\sqrt{2}\,k)$ \cite{fried1961plasma}. For our
system, we take the least-damped pair of roots, $\omega_{\mathrm{kin}}^{\pm}$,
as the reference for the two Langmuir waves. Because the Maxwellian is
symmetric in $v$, the two roots satisfy
$\omega_{\mathrm{kin}}^{-} = -(\omega_{\mathrm{kin}}^{+})^{*}$. Both waves thus have the
same damping rate $\gamma_{\mathrm{kin}}$, the kinetic rate. 
In contrast, the kinetic dispersion relation has no root corresponding to
the entropy mode, which has zero real frequency. Instead, the part of a perturbation
that is not a Langmuir wave decays by phase mixing. Because each electron streams at its own
velocity, the part of the perturbation carried by velocity $v$ advances in phase at the
rate $kv$, and the parts carried by different velocities become mutually out of phase. 

\subsection{Eigenvectors and the Langmuir plane}
\label{subsec:modes}

The dispersion relations of Sec.~\ref{subsec:dispersion} give the frequency of
each mode. Each mode also has a structure, its eigenvector, which gives the ratio of
$n_k$, $u_k$ and $p_k$ in that mode.
 By Eq.~(\ref{eq:local}), a small change of the
state evolves as a sum of these eigenmodes. The first two rows of $\mathbf{L}$ contain no closure term.
The first row gives $\omega n_k = k u_k$, and the second gives
$\omega u_k = k p_k + n_k/k$. These two relations determine the eigenvector for a
given $\omega$ and $k$,
\begin{equation}
\mathbf{v}(\omega) = \left(1,\ \frac{\omega}{k},\
\frac{\omega^2-1}{k^2}\right)^{T}
\label{eq:eigenvector}
\end{equation}
irrespective of the closure model.
Because the continuity and momentum equations follow exactly from the zeroth and
first velocity moments of the Vlasov equation without any assumptions,
the eigenvector of Eq.~(\ref{eq:eigenvector}) is exact for the kinetic system as well.
Different closures differ only in the heat flux,
which affects the dispersion relation and thus the eigenvector $\mathbf{v}(\omega)$.

We write $\mathbf{v}_{\mathrm{kin}}^{\pm} = \mathbf{v}(\omega_{\mathrm{kin}}^{\pm})$
for the eigenvectors of the kinetic Langmuir waves and decompose a state by using them. The pair
$\mathbf{v}_{\mathrm{kin}}^{\pm}$ spans a two-dimensional plane in the
three-dimensional space of states, the set of states
$a\mathbf{v}_{\mathrm{kin}}^{+} + b\mathbf{v}_{\mathrm{kin}}^{-}$ with complex $a$
and $b$. We call this plane the Langmuir plane, or simply the plane.
The part of a state that lies in the plane is a superposition of the two
Langmuir waves, and we call it the Langmuir part. The remaining component of the state
is its entropy part, orthogonal to the plane under the Euclidean inner product of
$(n_k, u_k, p_k)$ in normalized units.
 We name it after the entropy mode
of the fluid system, but it is not the component along the entropy eigenvector of any
closure.
The decomposition of a state into the Langmuir and entropy parts does not depend on
the closure, because the Langmuir plane is determined by kinetic theory.

A state can depart from the kinetic Langmuir
eigenmodes in two ways, by having an entropy part or by mixing the two waves within the plane.
The entropy part lies along the unit vector
\begin{align}
\hat{\mathbf{e}}_E =
\frac
{(\mathbf{v}_{\mathrm{kin}}^{+} \times \mathbf{v}_{\mathrm{kin}}^{-})^{*}}
{\lVert \mathbf{v}_{\mathrm{kin}}^{+} \times \mathbf{v}_{\mathrm{kin}}^{-} \rVert}
\end{align}
orthogonal to the Langmuir plane. We measure the first departure by the angle
$\alpha_E (\mathbf{y})$ between the state $\mathbf{y}$ and the plane, and the second by the angles $\alpha_{L^\pm} (\mathbf{y})$ between the Langmuir part of
$\mathbf{y}$ and $\mathbf{v}_{\mathrm{kin}}^{\pm}$, defined by
\begin{align}
\sin\alpha_E (\mathbf{y})
& =
\frac{|\hat{\mathbf{e}}_E^{\dagger} \mathbf{y}|}{\lVert\mathbf{y}\rVert},
\\
\cos\alpha_{L^\pm} (\mathbf{y})
& =
\frac
{|(\mathbf{v}_{\mathrm{kin}}^{\pm})^{\dagger} \mathbf{y}|}
{\lVert \mathbf{v}_{\mathrm{kin}}^{\pm} \rVert \lVert \mathbf{y} \rVert \cos \alpha_{E} (\mathbf{y})}.
\label{eq:angles}
\end{align}
When the argument is the state $\mathbf{y}$ itself, we drop it and write
$\alpha_E$ and $\alpha_{L^\pm}$. Because $\alpha_{L^\pm}$ depends only on the
Langmuir part, $\alpha_{L^\pm} = \alpha_{L^\pm}(\mathbf{y}_L)$ as well,
where $\mathbf{y}_L = \mathbf{y} - (\hat{\mathbf{e}}_{E}^{\dagger} \mathbf{y}) \hat{\mathbf{e}}_E$
is the projection of $\mathbf{y}$ onto the Langmuir plane.

\begin{figure}[tbp]
\centering
\includegraphics[width=\columnwidth]{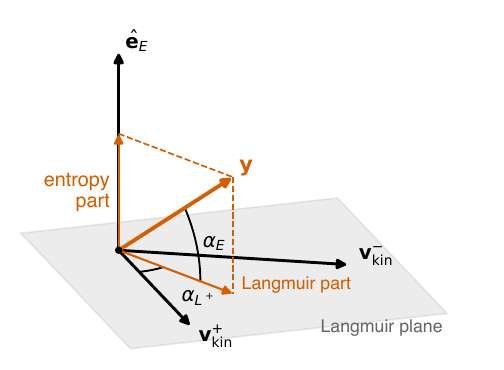}
\caption{\label{fig:geometry}Geometry of a state $\mathbf{y}$,
drawn as a schematic and not to scale. The space of states is complex. The
kinetic Langmuir eigenvectors $\mathbf{v}_{\mathrm{kin}}^{\pm}$ span the Langmuir plane, and
$\hat{\mathbf{e}}_E$ is orthogonal to both. The angle $\alpha_E$ lies between
$\mathbf{y}$ and the plane. The angle $\alpha_{L^+}$ lies between the Langmuir part of
$\mathbf{y}$ and $\mathbf{v}_{\mathrm{kin}}^{+}$.}
\end{figure}

Figure~\ref{fig:geometry} sketches this geometry for one state $\mathbf{y}$. The kinetic eigenvectors
$\mathbf{v}_{\mathrm{kin}}^{+}$ and $\mathbf{v}_{\mathrm{kin}}^{-}$ span the Langmuir plane, and $\hat{\mathbf{e}}_E$ is normal to it.
The state $\mathbf{y}$ splits into its Langmuir part in the plane and its entropy part along $\hat{\mathbf{e}}_E$.
The angle $\alpha_E$ lies between $\mathbf{y}$ and the plane, and the angle $\alpha_{L^+}$ lies between the
Langmuir part and $\mathbf{v}_{\mathrm{kin}}^{+}$. We use these angles in two ways. Along a trajectory, the
angles of the learned Langmuir eigenvectors measure how far these eigenvectors lie from the kinetic ones
(Sec.~\ref{subsec:res-operator-trajectory}). At prescribed states, the angles $\alpha_E$ and $\alpha_{L^+}$
of the state are the variables against which the operator test is evaluated (Sec.~\ref{subsec:res-prescribed}).

As a complex vector, a state has a phase. Both angles are defined by the modulus of the
inner product. Multiplying the whole state by a phase factor, which only shifts the
perturbation in $x$, therefore leaves $\alpha_E$, $\alpha_{L^\pm}$ and $\lVert\mathbf{y}\rVert$ unchanged.
Section~\ref{subsec:res-prescribed} tests whether the closure response is also
unchanged with respect to a phase shift.

\section{Methods}
\label{sec:methods}

\subsection{Kinetic simulations and training data}
\label{subsec:training-data}

The kinetic simulations provide both the training data for the
closure and the reference against which it is tested. Every kinetic simulation starts from the initial condition
\begin{align}
f(x,v,0) =
\Big[\, 1
&+ A_n \left( H_0(v) - H_2(v) \right) \cos(kx + \phi_n)
\nonumber \\
&+ A_u H_1(v) \cos(kx + \phi_u)
\nonumber \\
&+ A_p H_2(v) \cos(kx + \phi_p)
\,\Big] f_M(v)
\label{eq:hermite}
\end{align}
where
\begin{align}
f_M(v) &= \frac{1}{\sqrt{2\pi}} e^{-v^2/2}
\end{align}
is the Maxwellian. The Hermite polynomials of order zero to two are $H_0(v) = 1$,
$H_1(v) = v$ and $H_2(v) = (v^2 - 1)/2$.
We construct the initial condition from Hermite polynomials such that
the amplitudes $A_n$, $A_u$ and $A_p$ control the perturbations of the three moments
independently.
The conventional initial condition that has been used in
Vlasov simulations of Landau damping \cite{cheng1976integration},
$f(x, v, 0) = (1 + A_n \cos kx)\,f_M(v)$,
corresponds to the case $A_n = A_p$, $A_u = 0$, and $\phi_n = \phi_p$.
This initial condition perturbs the density and the pressure equally and
leaves the temperature unchanged.

We use two sets of training data.
The first set uses the conventional initial condition,
with $A_n = A_p = 10^{-2}$, $A_u = 0$, and $\phi_n = \phi_p = 0$.
These data are used in the trajectory test of Sec.~\ref{subsec:res-trajectory},
the operator test of Sec.~\ref{subsec:res-operator-trajectory}, and
the wavenumber sweep of Sec.~\ref{subsec:eigenmode-analysis-k}. The wavenumber sweep repeats this initial condition at
$k = 0.1, 0.2, \ldots, 1.0$.

The second set of training data perturbs the three moments independently, and
the initial states mix the moments in different proportions.
The proportions are given by the 27 combinations of
$A_n, A_u, A_p \in \{10^{-4}, 10^{-3}, 10^{-2}\}$. The norm of the initial state is
$\lVert\mathbf{y}\rVert = (A_n^2 + A_u^2 + A_p^2)^{1/2}/2$, because a perturbation
$A\cos kx$ has the Fourier amplitude $A/2$. For each combination, we draw five pairs
$(\phi_u, \phi_p)$, with each value drawn independently and uniformly from $[0, 2\pi)$. The pair determines the
phases of $u_k$ and $p_k$ relative to $n_k$. Different pairs produce states with different
directions, i.e., different angles $\alpha_E$ and $\alpha_{L^\pm}$ (Sec.~\ref{subsec:modes}). Together with
three single-moment states, which perturb one moment alone at $10^{-2}$, these combinations yield
$27 \times 5 + 3 = 138$ training states. For all training states, we fix $k = 0.5$ and $\phi_n = 0$.
Section~\ref{subsec:res-prescribed} tests the closures trained on these states
at the single wavenumber $k = 0.5$, both at training states and at unseen states.

We solve Eq.~(\ref{eq:vlasov}) with the Vlasov equation solver of
\gkeyll{} \cite{juno2018discontinuous}, in a periodic box of one wavelength,
$2\pi/k$, on a velocity grid of constant spacing $\Delta v$ over
$|v| \le 6$.
Unless otherwise stated, we use $N_x = 64$ cells in position and
$N_v = 64$ cells in velocity. The velocity grid spacing is
$\Delta v = 0.1875$.

On a velocity grid of constant spacing $\Delta v$, all return
to their initial values together after
\begin{equation}
t_{\mathrm{rec}} = \frac{2\pi}{k\,\Delta v}
\label{eq:recurrence}
\end{equation}
and the initial perturbation reappears. This recurrence is a numerical artifact of the discrete velocity grid.
Every simulation runs to $t = 50$. At $k = 0.5$, the recurrence time $t_{\mathrm{rec}} = 67$
lies beyond the end of the run.
At higher $k$, the recurrence time is shorter, e.g., $t_{\mathrm{rec}} = 42$ at $k = 0.8$.
At higher wavenumbers, the full training window therefore contains the
recurrence. We examine its effect by comparing training windows that do and do
not contain it (Sec.~\ref{subsec:closure}).

\subsection{ML closure}
\label{subsec:closure}

The closure supplies the heat flux. Here, FNO predicts the heat flux from the kinetic moments $n$, $u$ and $p$. We train FNO to predict one of two quantities, its target, either the heat flux
$q$ itself, or its spatial derivative $\partial q/\partial x$, which enters the pressure
equation directly ~\cite{huang2025learning}. On a single snapshot, $q$ depends on
$x$ alone, and we write this target as $dq/dx$. We mainly present the $q$ closures, because $q$
is the quantity that a closure supplies, as in the HP closure (Eq.~(\ref{eq:hp})).
This closure may be preferable in practice, because it allows one to implement
a numerical solver that satisfies the total energy conservation law.
However, this does not hold in general if the closure predicts $dq/dx$ directly.
Each FNO is trained on one of two training windows, i.e., the part of
each run used for training. The full window covers the run up to $t = 50$, and the
pre-recurrence window ends at the lowest peak of the oscillating kinetic
field $|E_k|$ before $t_{\mathrm{rec}}$. This window therefore excludes the recurrence and the
rise of the field toward it. Combining the two targets with the two windows yields four ML closures,
$q$(full), $q$(prerec), $dq/dx$(full) and $dq/dx$(prerec),
where prerec denotes the pre-recurrence window.

FNO receives the three moments $n_i$, $u_i$, $p_i$ at all grid points
($i = 1, \ldots, N_x$) and returns $q_i$ or $(dq/dx)_i$
at all grid points.
FNO is thus a map from $3 N_x$ inputs to $N_x$ outputs.
FNO standardizes each moment by subtracting the
training mean and dividing by the training standard
deviation. Because FNO couples positions through Fourier modes, the heat flux it returns at
one point depends on the moments at every point, which makes the map nonlocal in space. Inside
the network, a nonlinear activation function is applied to every intermediate value. As a result, the
FNO is not a linear map of the moments.

In each layer, FNO \cite{li2021fourier} couples different positions only through the
lowest Fourier modes of the box. The number of Fourier modes is three lowest modes and the spectral convolution of each layer discards the higher modes. FNO receives only the
three moments as input, not the position of each grid point.
Because FNO acts through the Fourier modes of a periodic box, a shift of the input moments in $x$
shifts its output by the same amount. This translation equivariance is a property of the architecture,
not a result of the training.

For the wavenumber sweep, we train FNO for each of the four ML closures at every
wavenumber, on the single run at that wavenumber. For the training states, we train $q$(full) and
$dq/dx$(full) on the runs from all training states together, because at $k = 0.5$ the two windows
coincide. From each run, we train on a random 80\% of the snapshots in the window
and withhold the remaining 20\%.

We use the \texttt{neuraloperator} package.
We train FNO for 100 epochs with the AdamW optimizer (learning rate
$10^{-3}$, weight decay $10^{-4}$), in batches of 32 snapshots,
with the relative $L_2$ error as the loss. For the short pre-recurrence windows
at $k = 0.7$--$1.0$, we omit the last batch of each epoch when it has fewer
than 32 snapshots. At these wavenumbers, the field decays rapidly. Near
the end of the window, it is many orders of magnitude smaller than at the start.
If the last batch contains only a few of these late snapshots, the denominator of the
relative error is a field that is almost zero. The error then becomes large, and
the training fails.

\subsection{Trajectory test}
\label{subsec:time-dependent}
The first test, which has been used by previous studies, integrates the fluid system closed by the ML
closure in time. The closed system is Eq.~(\ref{eq:three-moment}) at one wavenumber, with $q_k$
supplied by the ML closure.
Unlike the closed simulations of previous studies \cite{huang2025learning},
however, this system retains only the linear terms of the fluid equations.
We omit the mode coupling explicitly to isolate the linear response
of the closure.
Nevertheless, the closure itself need not be a linear map of
the state variables $\mathbf{y}$.

Because FNO operates in position space, supplying the heat flux to the
closed system requires Fourier transforms.
We first apply inverse Fourier transforms to
${n_k, u_k, p_k}$ to obtain the grid values of the three moments
${n_i, u_i, p_i} \, (i = 1, 2, \ldots, N_x)$ on the same grid points
as in the kinetic simulation.
These grid values are then input to FNO, which returns the heat flux $q_i$ at each grid point.
Finally, we Fourier transform $q_i$ and retain only
the Fourier amplitude $q_k$ at the wavenumber $k$, discarding
the other harmonics.
The same procedure yields $(dq/dx)_k$.

We integrate this system in time with the RK45 method of SciPy, with a relative
tolerance of $10^{-8}$. The
integration starts from the Fourier amplitudes of the kinetic simulation at
$t = 0$. Both systems thus start from the same state. The trajectory test
compares the temporal evolution of $|E_k(t)|$ in the two systems.

\subsection{Operator test}
\label{subsec:operator-state}

The second test examines the operator $\mathbf{L}$ itself
at an arbitrary state $\mathbf{y}_0$.
Because the functional form of the ML closure is not available, we evaluate
the operator numerically by central differences of its third row. All
derivatives in this paper are obtained in this way.

We take the density moment $n_k$ as an example.
We write the complex amplitude as
$n_k = \alpha_n + i\beta_n$. We displace its real part $\alpha_n$ by $\pm h$, with a difference step $h$ proportional to
$\lVert\mathbf{y}_0\rVert$, while $\beta_n$ and the other four
real numbers of $\mathbf{y}_0$ remain fixed. The difference step is relative because the state
decays by orders of magnitude along a damped trajectory. The step must be small, because the closure is not a linear map of the moments. A large step measures
its change over a finite distance rather than its derivative. However, the step must not be too small,
because FNO computes in single precision and a change of its
input that is too small is lost to rounding error. We therefore use a single difference step between these limits,
$h = 10^{-4}\lVert\mathbf{y}_0\rVert$, for every closure. Along a trajectory of the closed system, we exclude the
states below $\lVert\mathbf{y}_0\rVert = 10^{-6}$, where this step reaches the level of the rounding error. 
At each displaced state, we
evaluate FNO and extract $q_k$ from its output as in
Sec.~\ref{subsec:time-dependent}.
Displacing $\alpha_n$ by $\pm h$, and
then $\beta_n$ in the same way, yields
\begin{align}
\frac{\partial q_k}{\partial\alpha_n}
&\approx \frac{q_k(n_k + h, u_k, p_k) - q_k(n_k - h, u_k, p_k)}{2h},
\nonumber \\
\frac{\partial q_k}{\partial\beta_n}
&\approx \frac{q_k(n_k + ih, u_k, p_k) - q_k(n_k - ih, u_k, p_k)}{2h}.
\label{eq:central}
\end{align}
If $q_k$ is an analytic function of $n_k$, the Cauchy--Riemann relations relate
the two derivatives as
$\partial q_k/\partial\alpha_n = -i\,\partial q_k/\partial\beta_n$.
We evaluate the derivative as the average of the two,
\begin{equation}
\frac{\partial q_k}{\partial n_k}
= \frac{1}{2}\left(\frac{\partial q_k}{\partial\alpha_n}
                 - i\,\frac{\partial q_k}{\partial\beta_n}\right),
\label{eq:dmq}
\end{equation}
which gives the first entry, $-ik\,\partial q_k/\partial n_k$, of the third row in
Eq.~(\ref{eq:dFdy}). The same procedure, with $u_k$ or $p_k$ in place of $n_k$,
gives $\partial q_k/\partial u_k$ and $\partial q_k/\partial p_k$, which yield the other two
entries. For the $dq/dx$ target, the third row contains
$-\partial(dq/dx)_k/\partial n_k$, $-\partial(dq/dx)_k/\partial u_k$ and $-\partial(dq/dx)_k/\partial p_k$,
without the factor $ik$.

Once the operator is evaluated, we compute its eigenvalues and eigenvectors.
Each eigenvalue $\lambda$ of $\mathbf{L}$ gives the complex frequency
$i\lambda = \omega$. We label the modes by their real frequency. The mode with the
largest real frequency is the Langmuir mode $L^+$, the one with the smallest is $L^-$, and
the one between them is the entropy mode $E$. Using these as subscripts,
we denote the eigenvalues by $\omega_{L^+}$, $\omega_{L^-}$, and $\omega_E$.
The corresponding eigenvectors are
$\mathbf{w}_{L^+}$, $\mathbf{w}_{L^-}$, and $\mathbf{w}_E$. The imaginary parts of the eigenvalues are the
damping rates $\gamma_{L^\pm}$ and $\gamma_E$. We use the averages
$\omega_L = (\mathrm{Re}\,\omega_{L^+} - \mathrm{Re}\,\omega_{L^-})/2$ and
$\gamma_L = (\gamma_{L^+} + \gamma_{L^-})/2$. We also use the relative error
$\Delta\gamma/|\gamma_{\mathrm{kin}}| = (\gamma_L - \gamma_{\mathrm{kin}})/|\gamma_{\mathrm{kin}}|$,
which is zero at the kinetic rate and one in the adiabatic limit, where the damping vanishes.
Each eigenvector is $\mathbf{v}(\omega)$ of Eq.~(\ref{eq:eigenvector}) at its own eigenvalue
(Sec.~\ref{subsec:modes}) and lies in the same space of states $(n_k, u_k, p_k)$ as
$\mathbf{y}$. Along a trajectory, we also expand the state in the eigenvectors of
$\mathbf{L}$, $\mathbf{y} = \sum_j c_j \mathbf{w}_j$ with $j = L^+, L^-, E$. The density part
$n_{k,j}$ of each term gives the field $i n_{k,j}/k$ that the mode carries, and the entropy
fraction of the state is $|n_{k,E}|/\sum_j|n_{k,j}|$. We evaluate $\mathbf{L}$
along the trajectories of the closed system (Secs.~\ref{subsec:res-operator-trajectory}
and \ref{subsec:eigenmode-analysis-k}). Appendix~\ref{app:ladder} evaluates it along the
trajectory of the kinetic simulation. We also evaluate $\mathbf{L}$ at prescribed states, which we hold
fixed at $t = 0$ without time evolution (Sec.~\ref{subsec:res-prescribed}). The prescribed states are
training states (Sec.~\ref{subsec:training-data}) and unseen states, which are not in
the training data.

\section{Results}
\label{sec:results}
\subsection{Trajectory test}
\label{subsec:res-trajectory}

\begin{figure}[!htbp]
\centering
\includegraphics[width=\columnwidth]{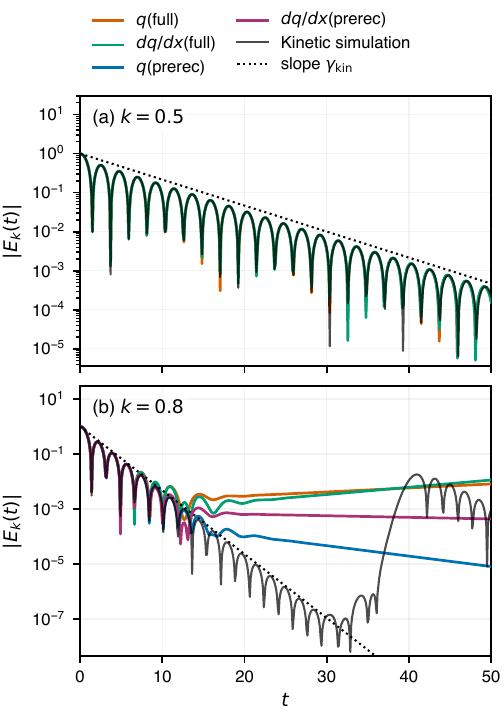}
\caption{\label{fig:efield}Electric-field amplitude $|E_k(t)|$ of the kinetic simulation and of
the four ML closures, normalized by its initial value: (a) $k = 0.5$, (b) $k = 0.8$. At $k = 0.5$ the two training
windows coincide, and only the full-window closures are drawn. The dotted line is the decay at
the kinetic rate $\gamma_{\mathrm{kin}}$. The recurrence time lies beyond the run in (a) and
inside it in (b). [Associated dataset available at \url{http://dx.doi.org/10.5281/zenodo.24718716}]\cite{kanda2026data}}
\end{figure}

This subsection tests whether the closed system reproduces the temporal trajectory
of the electric field $|E_k(t)|$ of the kinetic simulation, which is
the test that previous studies have used
\cite{huang2025learning,jess2026properties}.
The runs start from the conventional initial condition
(Sec.~\ref{subsec:training-data}).
Figure~\ref{fig:efield} compares $|E_k(t)|$ of the closed system
obtained with the four ML closures with that of the kinetic simulation
at (a) $k = 0.5$ and (b) $k = 0.8$.  At $k = 0.5$, where the two windows
(i.e., full and pre-recurrence) coincide, both closures reproduce
the kinetic trajectory over the whole run in Fig.~\ref{fig:efield}a, as in previous studies.

\begin{figure*}[tbp]
\centering
\includegraphics[width=\textwidth]{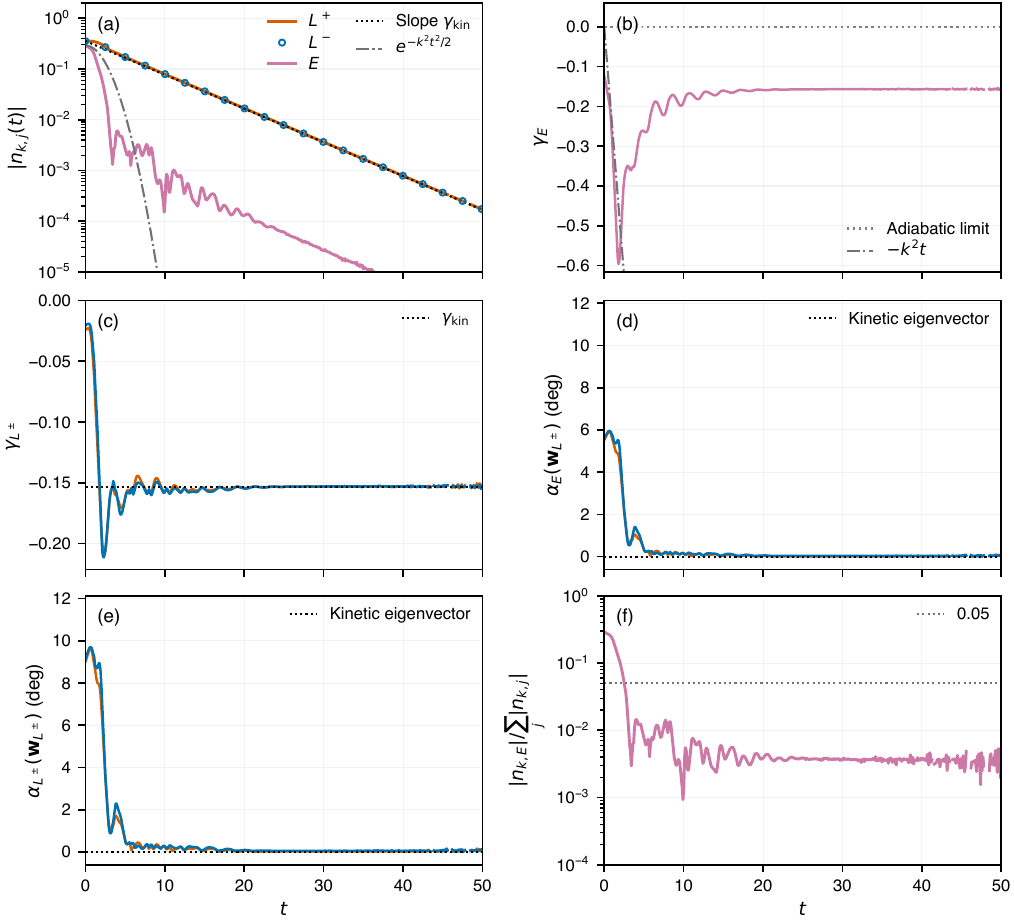}
\caption{\label{fig:modes}Modes of the operator with the $q$(full) closure against
$t$, along the trajectory of the closed system at $k = 0.5$. (a) Density amplitude
$|n_{k,j}(t)|$ carried by each mode of the state, normalized by the initial density $|n_k(0)|$, with $L^-$ drawn as open
circles. The dotted line has the kinetic slope, and the dash-dotted line is the
phase-mixing decay $e^{-k^2t^2/2}$ of a free-streaming perturbation
\cite{hammett1992fluid}. Each line starts at the initial fraction of the mode with which it is compared. (b) Damping rate $\gamma_E$ of the entropy mode, with the adiabatic
limit dotted and the decay rate of phase mixing, $-k^2t$, dash-dotted. Kinetic theory
has no entropy root. (c) Damping rates $\gamma_{L^\pm}$ of the two Langmuir modes, with
the kinetic rate $\gamma_{\mathrm{kin}}$ dotted. (d) Angle
$\alpha_E(\mathbf{w}_{L^\pm})$ of each learned Langmuir eigenvector out of
the Langmuir plane and (e) angle $\alpha_{L^\pm}(\mathbf{w}_{L^\pm})$ of its Langmuir
part from its kinetic eigenvector (Sec.~\ref{subsec:modes}), with the kinetic
eigenvector, $0^\circ$, dotted. (f) Entropy fraction of the total,
$|n_{k,E}|/\sum_j|n_{k,j}|$, with the value $0.05$ used in
Sec.~\ref{subsec:eigenmode-analysis-k} dotted. Color marks the mode, orange
for $L^+$, blue for $L^-$ and pink for the entropy mode. [Associated dataset available at \url{http://dx.doi.org/10.5281/zenodo.24718716}]\cite{kanda2026data}}
\end{figure*}

At $k = 0.8$, the closures agree with the kinetic trajectory in Fig.~\ref{fig:efield}b only up to $t \approx 13$ for the full window
and up to $t \approx 17$--$20$ for the pre-recurrence window, well before
$t_{\mathrm{rec}} = 42$. They then depart from it when the field has decreased to a few
times $10^{-3}$ and to below $10^{-3}$ of its initial value, respectively.
After the departure, the field
of the full-window closures grows, whereas that of the pre-recurrence closures
continues to decay, but far more slowly than the kinetic field
(Fig.~\ref{fig:efield}b). According to Appendix~\ref{app:k08}, the growth depends
on the training.
The training window
thus delays the departure but does not remove it.

The closed system therefore passes the
trajectory test over the whole run at $k = 0.5$, but at $k = 0.8$ only until
$t \approx 13$--$20$.
The trajectory test alone, however, does not determine the damping rate of the closed system
at each time or the modes that carry the field.
This information is needed to interpret the departure observed at $k = 0.8$.
In the next subsection,
we evaluate the operator along the trajectory at $k = 0.5$,
which reproduces the kinetic simulation over the whole run.

\subsection{Operator test along the trajectory}
\label{subsec:res-operator-trajectory}

Along the trajectory, we compute the operator $\mathbf{L}$ at each time by the method of
Sec.~\ref{subsec:operator-state}.
We decompose the
state into the eigenvectors of $\mathbf{L}$ , whose eigenvalues
give the complex frequencies of the three modes.

Figure~\ref{fig:modes} summarizes the operator test along the trajectory
at $k = 0.5$.
The contributions to the density perturbation are shown in Fig.~\ref{fig:modes}a
for all modes.
The entropy mode decreases by more than an order of magnitude by $t \approx 3$,
and later in the run it continues to decay, with fluctuations, by more than another
order of magnitude. In contrast, the two Langmuir modes decay at a nearly constant
rate, close to the kinetic rate $\gamma_{\mathrm{kin}}$.
The initial rapid decay of
the entropy mode is compared with the phase-mixing decay of a free-streaming perturbation in a Maxwellian,
$n_k \propto e^{-k^2t^2/2}$ \cite{hammett1992fluid} (dash-dotted line).
Although the agreement is only qualitative, it suggests that the ML closure
models the phase-mixing effect in part.

Figures~\ref{fig:modes}b and c present the instantaneous damping rate
of each mode. The rates change in time, most strongly during an early period of the
run that we call the transient.
The damping rate $\gamma_E$ of the entropy mode approximately agrees with
the phase-mixing rate $-k^2t$ up to $t \approx 2$ and then becomes smaller in magnitude than it
(Fig.~\ref{fig:modes}b). The deviation is expected, because the decay rate of phase mixing, $-k^2t$, increases in
magnitude with time, which means that phase mixing is not a mode of the form $e^{-i\omega t}$.

The Langmuir damping rates $\gamma_{L^\pm}$ oscillate during the transient
and converge to $\gamma_{\mathrm{kin}}$
after it (Fig.~\ref{fig:modes}c). Because a linear
closure would yield the same operator at every state
(Sec.~\ref{subsec:linear}), the change in time implies that
the ML closure is nonlinear, involving a state dependence of the operator.

Figure~\ref{fig:modes}d compares the learned Langmuir eigenvectors
$\mathbf{w}_{L^\pm}$ with the kinetic ones through the angle
$\alpha_E(\mathbf{w}_{L^\pm})$ out of the Langmuir plane, and Fig.~\ref{fig:modes}e through the angle
$\alpha_{L^\pm}(\mathbf{w}_{L^\pm})$ from the kinetic eigenvector within the plane
(Sec.~\ref{subsec:modes}; Fig.~\ref{fig:geometry}).
These are the angles of Eq.~(\ref{eq:angles}) evaluated for the learned eigenvector
$\mathbf{w}_{L^\pm}$ in place of $\mathbf{y}$ and depend on neither its norm nor its phase.
At $t = 0$ each learned Langmuir eigenvector lies about $5^\circ$ out of the
Langmuir plane (Fig.~\ref{fig:modes}d) and, within it, about $9^\circ$ from the
kinetic one (Fig.~\ref{fig:modes}e). Both angles decrease to below $1^\circ$ by
$t \approx 5$.
Nothing in the ML closure enforces the symmetry of the kinetic roots
(Sec.~\ref{subsec:dispersion}). Nevertheless, the $L^-$ mode has nearly the same time dependence as $L^+$
(Figs.~\ref{fig:modes}c--e).

Figure~\ref{fig:modes}f gives the entropy fraction of the state,
$|n_{k,E}|/\sum_j|n_{k,j}|$ (Sec.~\ref{subsec:operator-state}).
Because the entropy mode decays rapidly, the entropy fraction falls early in the run, which indicates that
the state consists mainly of the two learned Langmuir modes.

Appendix~\ref{app:k08} presents the operator test along the trajectory at $k = 0.8$
for the full-window closures. In addition to the initial transient,
the discrepancy between the closed system and the kinetic simulation beyond
$t \approx 13$ (Sec.~\ref{subsec:res-trajectory}) may also be explained by a large entropy fraction of the state
together with a weaker Langmuir damping of the operator.

The operator test along the trajectory therefore indicates that the operator of the ML closure
does not always reproduce the kinetic linear response, even on a trajectory
that agrees with the kinetic simulation.
During the transient, when the entropy fraction of the state is large,
the eigenvalues and eigenvectors of the two Langmuir modes depart from the kinetic ones.
After the transient, both of them agree with kinetic theory (Figs.~\ref{fig:modes}a and c--e).

\subsection{Operator test across wavenumbers}
\label{subsec:eigenmode-analysis-k}

To test whether this agreement holds at other wavenumbers, we repeat the operator test of Sec.~\ref{subsec:res-operator-trajectory} at various
wavenumbers, along the trajectory from the same initial condition, with
closures trained independently at each $k$.

The eigenvalues vary in time
and approach the kinetic values only while the entropy fraction
of the state is small. For each run, we evaluate the rates only at the
times when the entropy fraction is below 0.05 (Fig.~\ref{fig:modes}f). We take the median of each rate over these times, and
bars give the range over these times. For comparison, we also take the
median for the $q$(full) closure later in the run, $t \ge t_{\mathrm{transient}} = 15$.

\begin{figure}[tbp]
\centering
\includegraphics[width=\columnwidth]{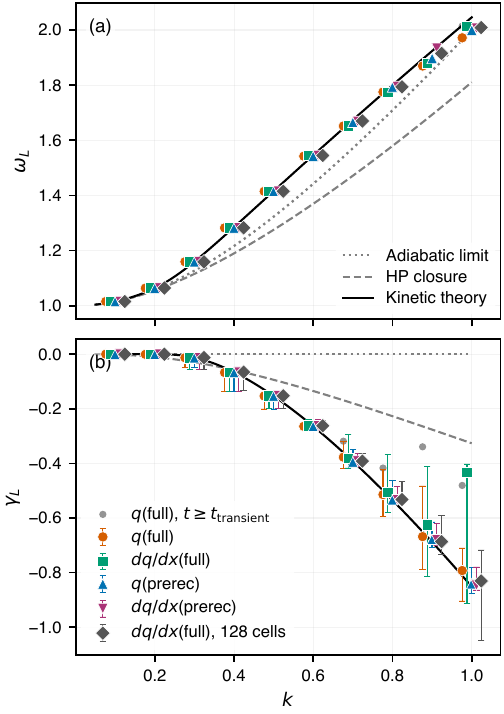}
\caption{\label{fig:dispersion}(a) Real frequency $\omega_L$ and (b) damping
rate $\gamma_L$, both averaged over the two Langmuir modes, against $k$ at the
times when the entropy fraction is below 5\%, $|n_{k,E}|/\sum_j|n_{k,j}| < 0.05$
(Fig.~\ref{fig:modes}f). Each marker is the median over these times, and the bars
in (b) are its range. Gray markers are the median of $q$(full) over
$t \ge t_{\mathrm{transient}}$. Lines are the kinetic, HP and adiabatic references.
Diamonds are $dq/dx$(full) trained on runs with 128 velocity cells. The markers of
the closures are shifted slightly in $k$ to avoid overlap. [Associated dataset available at \url{http://dx.doi.org/10.5281/zenodo.24718716}]\cite{kanda2026data}}
\end{figure}

Figure~\ref{fig:dispersion} plots, against $k$, (a) the real frequency $\omega_L$ and
(b) the damping rate $\gamma_L$. In addition to the four
ML closures of Sec.~\ref{subsec:closure},
Fig.~\ref{fig:dispersion} includes two further cases. The gray markers give $q$(full) over
$t \ge t_{\mathrm{transient}}$, and the diamonds give $dq/dx$(full) trained on runs with $N_v = 128$.
These runs halve $\Delta v$, which shifts $t_{\mathrm{rec}}$ (Eq.~(\ref{eq:recurrence})) beyond
$t = 50$ for all $k \le 1.0$. At the selected times, the ML closures closely reproduce the kinetic dispersion
relation, drawn as solid lines in Figs.~\ref{fig:dispersion}a and b. The damping rate agrees with
$\gamma_{\mathrm{kin}}$ to within about $10\%$ from $k = 0.3$ to $1.0$ for every
closure (Fig.~\ref{fig:dispersion}b), with one exception at $k = 1.0$ (below).
Above $k = 0.6$, however, the selected times lie within the transient,
between $t \approx 2$ and $14$, where the rates still oscillate.
At $k = 0.9$ and $1.0$, most selected times lie within the first few
time units. The exception is $dq/dx$(full) at $k = 1.0$, whose damping is
weaker than the kinetic damping by about one half. Its learned Langmuir eigenvectors are tilted from the kinetic
ones by several degrees. Consequently, a small entropy fraction does not imply a small entropy
part, and the selection includes the weaker rate that its operator retains from
$t \approx 6$ onward.

Later in the run, $t \ge t_{\mathrm{transient}}$, the full-window closures damp more
weakly than kinetic theory above $k = 0.6$, by up to about one half (gray markers
for $q$(full)). This result suggests that the departure of the trajectory at $k = 0.8$
(Fig.~\ref{fig:efield}b) is a general feature at high $k$. The pre-recurrence closures, in contrast, agree with
$\gamma_{\mathrm{kin}}$ over $t \ge t_{\mathrm{transient}}$ to within about $3\%$ up to
$k = 1.0$. The
$dq/dx$ closure trained on the 128-cell runs agrees with $\gamma_{\mathrm{kin}}$ after the
transient up to $k = 0.8$. However, it departs from it at $k = 0.9$, and more
strongly at $k = 1.0$. This comparison suggests that the recurrence in the training data causes part of the departure but, above $k = 0.8$, not all of it. Section~\ref{subsec:disc-technical}
discusses the possible causes.

In summary, the ML closure trained independently
at each $k$ reproduces the kinetic dispersion relation while the entropy fraction
of the state is small. Later in the run, $t \ge t_{\mathrm{transient}}$, the
full-window closures damp more weakly than kinetic theory above $k = 0.6$, whereas
the pre-recurrence closures still agree with it.

\subsection{Operator test at prescribed states}
\label{subsec:res-prescribed}

Sections~\ref{subsec:res-operator-trajectory} and \ref{subsec:eigenmode-analysis-k}
evaluate the operator only at states that a trajectory visits. This subsection evaluates the operator of the $q$(full) closure at $k = 0.5$
at both kinds of prescribed states, the training states ($t = 0$) of
Sec.~\ref{subsec:training-data} and the unseen states described below.

Because the state is complex (Sec.~\ref{subsec:modes}), its entropy part and its Langmuir part
each have a phase, which neither
$\lVert\mathbf{y}\rVert$ nor the angles of Eq.~(\ref{eq:angles}) fix, since both use moduli. To
sample their relative phase at eight values, we multiply one part of each state by the eight phase
factors $e^{2\pi i j/8}$, $j = 0, \ldots, 7$, as specified below, and evaluate $\mathbf{L}$
and the damping rate at each of the eight resulting states.
In the figures of this subsection, each marker is the mean of the relative damping-rate error
$\Delta\gamma/|\gamma_{\mathrm{kin}}|$ (Sec.~\ref{subsec:operator-state})
over the eight phase factors, and its vertical bar is the range over the phase factors.
Because eight phases sample the phase coarsely, the range of the
damping rate over them is a lower bound on its full range.

At the training states, we multiply the entropy part by the phase factors.
We also consider the projection $\mathbf{y}_L$ of the state onto the Langmuir plane.
For these projections, we multiply the in-plane component orthogonal to $\mathbf{v}_{\mathrm{kin}}^{+}$ by the phase factors instead.
For each amplitude combination (Sec.~\ref{subsec:training-data}), the error is then
averaged over its five phase pairs.
Each marker represents one combination.
This marker is placed at the mean angle
of the five pairs, with a horizontal bar for the range of the angle.

The unseen states are the kinetic eigenvector $\mathbf{v}_{\mathrm{kin}}^{+}$ scaled to
$\lVert\mathbf{y}\rVert = 10^{-4}$, $10^{-3}$, $7.5\times10^{-3}$ and $10^{-2}$, which span the training
amplitudes, and rotated by $\alpha_E$ toward $\hat{\mathbf{e}}_E$ or by $\alpha_{L^+}$ within the Langmuir
plane. We apply the phase factors to the rotated states in the same way as to the training states.
For the unrotated eigenvector, we multiply the whole state, which only shifts
the perturbation in $x$.

\begin{figure}[tbp]
\centering
\includegraphics[width=\columnwidth]{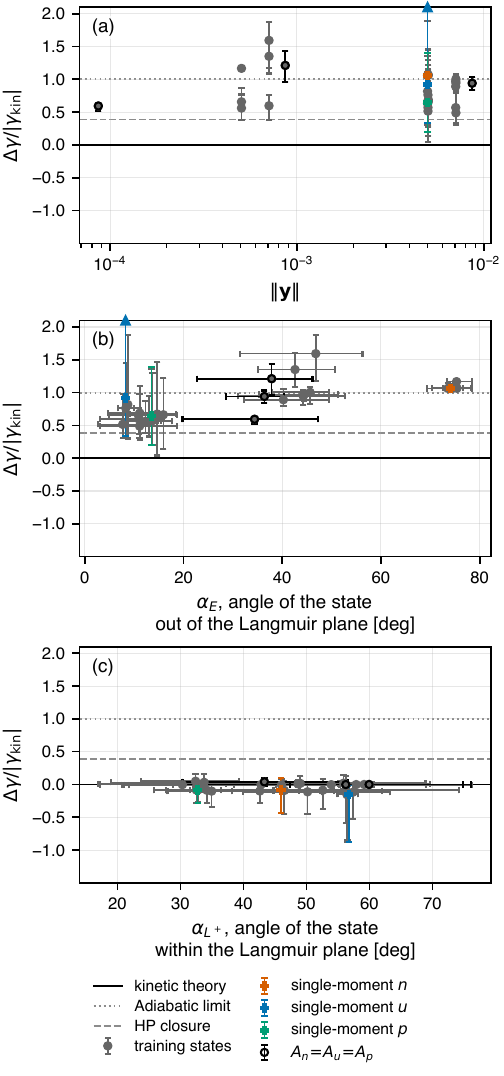}
\caption{\label{fig:ongrid}Relative damping-rate error $\Delta\gamma/|\gamma_{\mathrm{kin}}|$
of the $q$(full) closure at the training states at $t = 0$, against
(a) the amplitude $\lVert\mathbf{y}\rVert$, (b) the angle $\alpha_E$ of the state out of the
Langmuir plane (Fig.~\ref{fig:geometry}) and (c) the angle $\alpha_{L^+}$ within the plane.
In (c) the entropy part of each state is removed at the same $\lVert\mathbf{y}\rVert$.
Markers and bars are defined in Sec.~\ref{subsec:res-prescribed}.
Small gray circles are the training combinations. The single-moment states are circles ($n$),
squares ($u$) and triangles ($p$). Diamonds are the combinations with
$A_n = A_u = A_p$. Bars shorter than the marker are hidden. Bars that extend beyond the axis are
truncated and marked with an arrow. [Associated dataset available at \url{http://dx.doi.org/10.5281/zenodo.24718716}]\cite{kanda2026data}}
\end{figure}
\begin{figure}[tbp]
\centering
\includegraphics[width=\columnwidth]{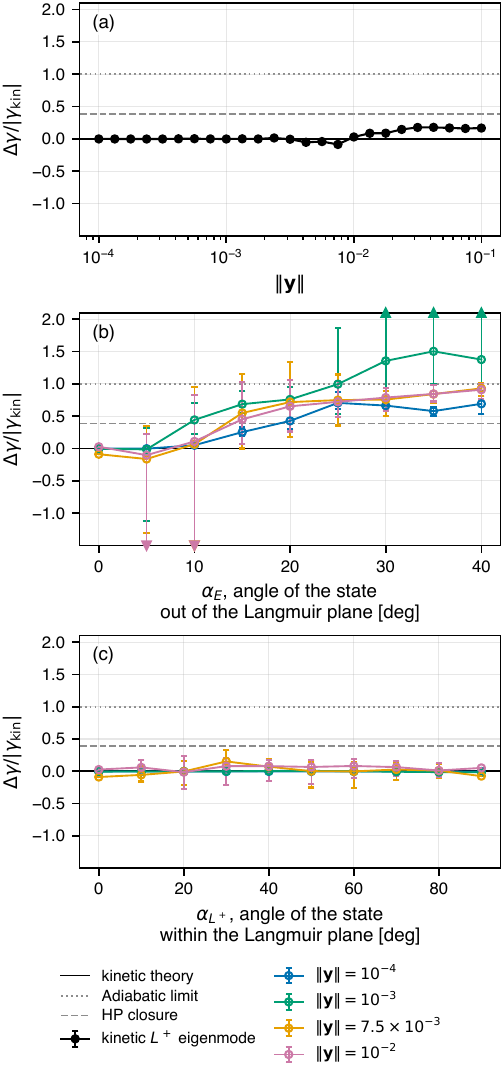}
\caption{\label{fig:matched}Relative damping-rate error $\Delta\gamma/|\gamma_{\mathrm{kin}}|$
of the $q$(full) closure at states built from the kinetic $L^+$ eigenvector: (a) the unrotated eigenvector against
$\lVert\mathbf{y}\rVert$; the eigenvector rotated (b) out of the Langmuir plane by
$\alpha_E$ (Fig.~\ref{fig:geometry}) and (c) within it by $\alpha_{L^+}$. The rotated states have
$\lVert\mathbf{y}\rVert = 10^{-4}$, $10^{-3}$, $7.5\times10^{-3}$ and $10^{-2}$. Markers give
the mean over the eight phase factors, and bars give their range. In (b) and (c), lines join
the markers of one amplitude. Bars shorter than the marker are hidden. Bars that extend beyond
the axis are truncated and marked with an arrow. Lines mark the kinetic rate (zero), the HP closure
and the adiabatic limit (one). [Associated dataset available at \url{http://dx.doi.org/10.5281/zenodo.24718716}]\cite{kanda2026data}}
\end{figure}

Figure~\ref{fig:ongrid} plots the damping-rate error at the training states against
(a) the amplitude $\lVert\mathbf{y}\rVert$, (b) the angle $\alpha_E$ and (c) the angle $\alpha_{L^+}$ of the
projection $\mathbf{y}_L$. In Fig.~\ref{fig:ongrid}a, the damping-rate error at the training states lies between about 0.5 and 1.6 for every
amplitude combination, from $\lVert\mathbf{y}\rVert = 10^{-4}$ to $10^{-2}$. For all combination means, the Langmuir damping of the operator is thus at most about
half of the kinetic damping. The error increases with the mean $\alpha_E$ of the
combination in Fig.~\ref{fig:ongrid}b. Combinations with a mean $\alpha_E$ below about $20^\circ$
have errors between about 0.5 and 0.9. Combinations with a mean $\alpha_E$ above about $40^\circ$ have errors
close to or above one. An error above one means that the Langmuir mode grows. Within most combinations, where only
the phase pair varies, the error also increases with $\alpha_E$.
The three single-moment states, which perturb $n$, $u$ or $p$ alone (Sec.~\ref{subsec:training-data}),
lie within the spread of the combinations at similar $\alpha_E$ (Fig.~\ref{fig:ongrid}b).
The density state lies far from the Langmuir plane, with an error close to one, whereas the
velocity and pressure states lie close to the plane.

Figure~\ref{fig:ongrid}c gives the error for the projection $\mathbf{y}_L$ of each state onto the
Langmuir plane, rescaled to the original norm, that is, with the entropy part removed. The error is then no longer close to one at any training state, and
every combination mean lies within about 0.2 of zero. The vertical bars, however,
reach about $-0.9$.

Figure~\ref{fig:matched} presents the error at the unseen states built from
$\mathbf{v}_{\mathrm{kin}}^{+}$, with (a) the unrotated eigenvector against $\lVert\mathbf{y}\rVert$,
(b) the eigenvector rotated out of the Langmuir plane by $\alpha_E$ and (c) the eigenvector rotated
within the plane by $\alpha_{L^+}$. These states exhibit the same dependence on $\alpha_E$ as the
training states.
In Fig.~\ref{fig:matched}a, the unrotated eigenvector $\mathbf{v}_{\mathrm{kin}}^{+}$ has an error within about 0.01 of zero
up to $\lVert\mathbf{y}\rVert \approx 3\times10^{-3}$. Between about
$4\times10^{-3}$ and $8\times10^{-3}$, its damping is stronger than the kinetic damping by up to
about one tenth. Above $10^{-2}$, beyond the training amplitudes, its damping is weaker by up to
about one fifth. For this reason, the rotations include $\lVert\mathbf{y}\rVert = 7.5\times10^{-3}$,
where the departure is largest within the training amplitudes. 
For the unrotated eigenvector, the damping rate is nearly independent of the phase (negligible bars in Fig.~\ref{fig:matched}a), as expected from the translation equivariance of the FNO closure (Sec.~\ref{subsec:closure}).

In Fig.~\ref{fig:matched}b, a rotation out of the Langmuir plane increases the error at all amplitudes. The mean error lies within about 0.2 of zero up to
$\alpha_E = 5^\circ$ and increases from $10^\circ$. At $40^\circ$, the mean error lies between
about 0.7 and 1.4. Because only $\alpha_E$ varies at a fixed
$\lVert\mathbf{y}\rVert$ in Fig.~\ref{fig:matched}b, the increase of the error is associated with
the entropy part and not with the amplitude. A rotation within the plane, in contrast, leaves the
mean error within about 0.15 of zero at all angles and amplitudes in Fig.~\ref{fig:matched}c.
The error at individual
phase factors does not exceed about 0.3 in magnitude.

At prescribed states, the damping-rate error of the ML closure increases with $\alpha_E$
(Figs.~\ref{fig:ongrid} and \ref{fig:matched}). This increase holds at the training
states and, at all amplitudes tested, at the unseen states. The error averaged over the phase factors remains close to zero for states in the Langmuir plane, although single phase factors reach about $-0.9$ at the training states. The $dq/dx$(full) closure yields the same contrast
(Appendix~\ref{app:dqdx}).

\section{Discussion}
\label{sec:discussion}

\subsection{Importance of the operator test}
\label{subsec:disc-eigenmode}

Previous studies compared two quantities with kinetic data, the heat flux
itself \cite{wei2023closure,jess2026properties} and, in the trajectory test, the
time history of the electric field of the closed system
\cite{huang2025learning,jess2026properties}.
Our closed system reproduces this field except for the late-time departure
at high wavenumbers (Sec.~\ref{subsec:res-trajectory}).
A matching field,
however, does not by itself establish that the closure returns the kinetic response.
In the linear regime, the field at each time is a superposition of the eigenmodes of the
operator. A matching field
can mask eigenmodes that differ from the kinetic ones.
The operator test, in contrast,
decomposes the closed system into its eigenmodes and compares each eigenmode
directly with kinetic theory. A departure of one eigenmode then cannot be masked
by the others.

A matching field is also insufficient because the operator of the ML
closure tested depends on the state. Linear theory assumes one operator, whose eigenmodes are fixed in time.
The eigenmodes of the operator of the ML closure, however, change with the state along the trajectory
(Sec.~\ref{subsec:res-operator-trajectory}). A damping rate or a mode content fitted to the time history of the field therefore need not describe the operator at any single state.
The trajectory depends on the heat flux $q_k(\mathbf{y})$ that the closure
returns at the states it visits, whereas the operator depends on the
local response $\partial\mathcal{F}/\partial\mathbf{y}$ to a small change in any direction
(Sec.~\ref{subsec:linear}).
 At the start of a run, during the transient, the local response of the closure can
depart from kinetic theory while the field of the closed system remains close to the kinetic field.
This combination occurs along the trajectory from the conventional initial condition at $k = 0.5$
(Secs.~\ref{subsec:res-trajectory} and \ref{subsec:res-operator-trajectory}) and from the three training states of Appendix~\ref{app:ladder}
in which at least one of $A_n$, $A_u$ and $A_p$ equals $10^{-2}$.
Of the two tests, only the operator test reveals this departure.

The operator test provides a physics-based method for
validating the local response of the closure.
The test requires no explicit formula for the closure, because it differentiates
the closure numerically at a chosen state (Sec.~\ref{subsec:operator-state}). The
test therefore applies to any differentiable closure, including a closure
predicted by a neural network, provided that it is instantaneous.
A separate study is needed to extend the operator test to a non-instantaneous closure
that depends on the history of the state \cite{burles2026neural}.

\subsection{Failure of the entropy mode}
\label{subsec:disc-entropy}

The operator test yields the same result along the trajectory and at prescribed states (Secs.~\ref{subsec:res-operator-trajectory} and \ref{subsec:res-prescribed}).
The operator of the ML closure departs from kinetic theory whenever the entropy
fraction of the state is large. In contrast, the operator remains close to kinetic
theory at most amplitudes when the state lies in the Langmuir plane. These results suggest that the departure depends on the entropy fraction of
the state rather than on the time or on whether the state belongs to the training data.

With a linear
closure such as the HP closure, the entropy mode decays without propagating, at a single rate, $\gamma_E$, which
does not change in time (Sec.~\ref{subsec:dispersion}). A collisionless plasma has
no such mode, and the entropy part of a perturbation decays instead by phase
mixing. The rate of phase mixing increases in time (Sec.~\ref{subsec:res-operator-trajectory}). Consequently, no damping rate that is constant
in time can represent it. The three-moment system nevertheless has only the
entropy mode to carry this decay. We attribute the missing damping to the fit of the closure
to phase mixing, which a fluid mode cannot represent.
 Early in the run, the operator of the closure changes with the state, and the closed system may approximate phase mixing in this way.

Training alone is unlikely to correct the missing damping.
 In the kinetic simulations, phase mixing removes
the entropy part from the three moments faster than the Langmuir waves decay
(Secs.~\ref{subsec:dispersion} and \ref{subsec:res-operator-trajectory}), and the later
snapshots thus carry almost no signal from it.
The training data therefore constrain the response of the closure to the entropy
part only during the early transient. Later in the run, the damping rate $\gamma_E$ of the
entropy mode remains unconstrained. At high wavenumbers, this lack of constraint has a visible effect on
the trajectory. Once the Langmuir part has decayed, the poorly constrained entropy
mode carries the field, and the field departs from the kinetic decay. This departure occurs even
for the closures whose Langmuir damping remains at the kinetic rate (Appendix~\ref{app:k08}).
The departure of the trajectory at high wavenumbers is likely to be a second
consequence of the failure of the entropy mode.

\subsection{Implications for more general closures}
\label{subsec:disc-implications}

Because phase mixing acts in every collisionless plasma, we expect the same
failure to occur beyond the system studied here. Our system is one of the simplest
in which a closure must model Landau damping alone. The system has three
moments, one wavenumber, one species, an electrostatic field, linear perturbations and
an instantaneous closure (Sec.~\ref{subsec:vlasov}). We also tested only one network
architecture.
A closure for fluid-based simulations of complex systems requires
more moments, multiple wavenumbers, multiple species, electromagnetic fields and
nonlinear effects. Phase mixing, however, is present in all of them as an
intrinsic property.
Any closure must represent the decay by phase mixing, or at least be checked for it.

The same reasoning suggests a guideline for building a more physically grounded closure.
If the same mechanism acts in a system with more degrees of freedom, the weakly damped kinetic
eigenvectors span the analogue of the Langmuir plane. We then expect an ML
closure to return the kinetic response for states in this subspace. Like our closure,
it would not reproduce this response for the part of a state outside the subspace.
An ML closure could be trained to receive the two parts, separated in
advance, as separate inputs.
Separating the inputs incorporates the linear kinetic response into the closure by
design, which may help to avoid the failure associated with the entropy mode.
Without such a decomposition, an ML closure trained as a black box may
reproduce the trajectory without representing the kinetic response.

We studied only the linear response, although one motivation for ML
closures is to introduce nonlinear kinetic effects into simulations of complex
systems. The operator test itself is not limited to linear closures, because it
linearizes the closure about a chosen state. The test requires a kinetic reference for small
perturbations of that state, which is available to us only near a Maxwellian. Around a
strongly nonlinear state, the reference would have to be obtained from the kinetic
system linearized about that state. In the linear regime, the part
of a perturbation outside the Langmuir plane, or its analogue, decays by phase
mixing within a short time. However, the fine structure that phase mixing
creates in velocity may persist longer in nonlinear dynamics.
Whether the nonlinear dynamics remain close to this plane or its analogue is
an open question.
Nevertheless, reproducing the linear kinetic response is a desirable property
for a more general closure that may be extended to nonlinear regimes.

\subsection{Technical aspects}
\label{subsec:disc-technical}

At high wavenumbers, the amount by which the Langmuir damping weakens after the transient
appears to depend on the training data rather than on the physics of phase mixing.
 One
cause is the numerical recurrence of the kinetic simulations
(Sec.~\ref{subsec:training-data}). Because the simulation has only a finite set of velocities, the perturbation that phase
mixing has removed reappears at the recurrence time.
When this time lies inside the run, the full-window closures are trained on snapshots in
which the entropy part and the field grow again. The late Langmuir damping of these closures is then weaker
than the kinetic damping. Ending the training window before the field increases at the recurrence removes this effect, as the
pre-recurrence closures indicate (Sec.~\ref{subsec:eigenmode-analysis-k}).
 A finer
velocity grid removes it at most
wavenumbers (Sec.~\ref{subsec:eigenmode-analysis-k}). An ML closure trained on kinetic simulations should therefore exclude the
recurrence, including the rise of the field before it, from its training data. The
choice of target, $q$ or $dq/dx$, does not change any of the conclusions
above (Sec.~\ref{subsec:res-prescribed} and Appendix~\ref{app:dqdx}).
\section{Conclusion}
\label{sec:conclusion}

ML closures trained on kinetic simulations have been shown to capture
kinetic effects, such as Landau damping, in fluid simulations.
However, methods to validate such closures have not yet
been established.
Previous studies have validated such closures by comparing the heat flux with kinetic data and by the trajectory test, which evaluates
the closed system only along the states that its trajectory visits.
We introduce the operator test, which constructs the linearized operator of the closed system from the local response of a
closure at any chosen state. The test compares the eigenvalues and eigenvectors of this operator with kinetic theory.
The operator test therefore validates the closure against the known physics.
Because the operator test differentiates the closure without an explicit formula for the
closure, it applies
to any closure that is differentiable and instantaneous.

The operator test
indicates that the failure of the closure is associated with the entropy mode,
whose kinetic counterpart is phase mixing.
 The departure from the kinetic
damping grows with the entropy part of the state. The results suggest that the closure has learned the kinetic
response of the Langmuir waves, but not that of the part of a state that phase mixing
removes.
  The same failure is also likely to cause the field of the closed
system to depart from the kinetic decay at high wavenumbers.
 At these wavenumbers, the Langmuir waves decay
quickly, and the weakly damped entropy mode then carries the field. This missing
damping suggests a fundamental
difficulty in representing phase mixing with a finite number of moments.
Although our tests use a system with several simplifications, we expect the
problem to be generic, because phase mixing is an intrinsic property of
collisionless plasmas. Users of ML closures in fluid simulations
should be aware of this possible failure. Two practical lessons follow for building
such closures. First, a closure may split the state internally into the subspace
consisting of the weakly damped kinetic eigenmodes and the rest, to avoid the failure
associated with the latter. Second, the training data from kinetic simulations
should be chosen to avoid the numerical recurrence.

Simulations of large-scale complex systems, such as planetary magnetospheres and
collisionless accretion flows around black holes, require domains far larger than
a kinetic simulation can cover. An ML closure used in such simulations is therefore likely to
encounter states that are not in its training data.
The operator test requires only a linear kinetic reference, and validating the
closure with it may provide a basis for such modeling.
 \break
\appendix
\section{\texorpdfstring{Operator test along the trajectory at $k = 0.8$}{Operator test along the trajectory at k = 0.8}}
\label{app:k08}

\begin{figure*}[tbp]
\centering
\includegraphics[width=\textwidth]{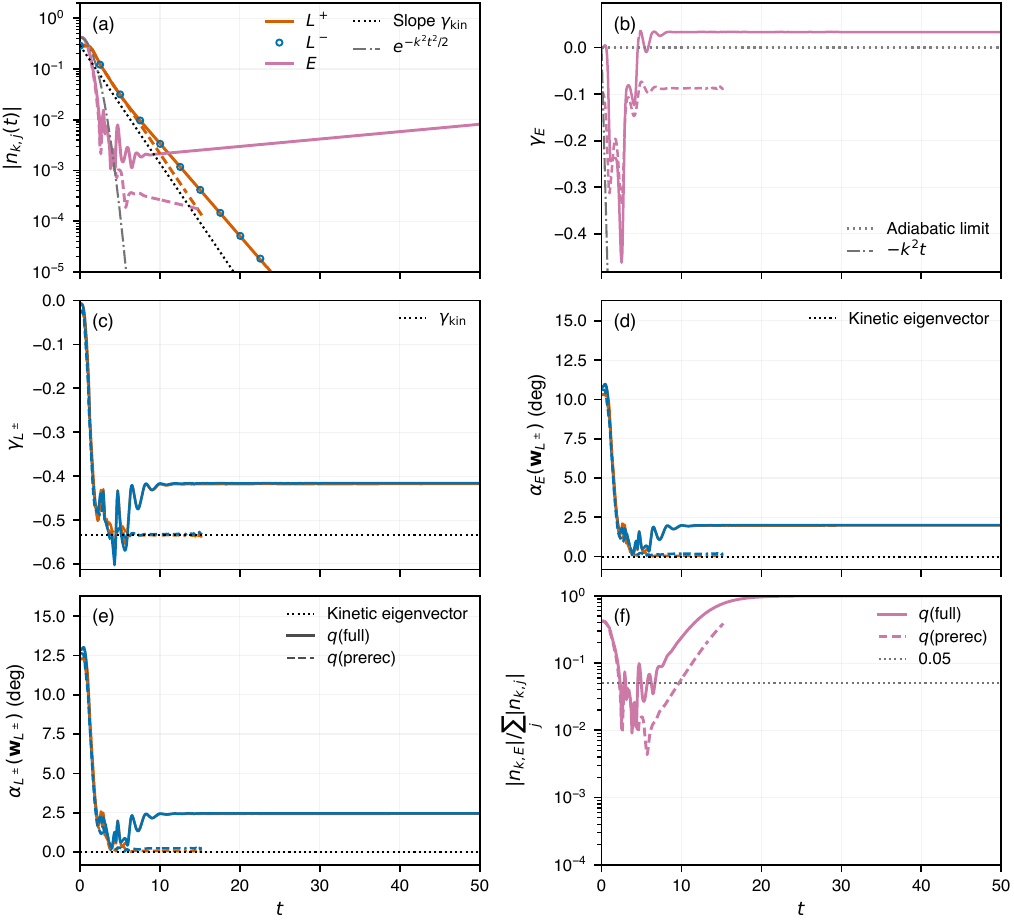}
\caption{\label{fig:app-traj-k08}Modes of the operator along the closed
trajectory at $k = 0.8$, in the layout of Fig.~\ref{fig:modes}, for $q$(full)
(solid) and $q$(prerec) (dashed). In panel (a), $L^-$ is drawn for $q$(full) only. Colors and
reference lines are as in Fig.~\ref{fig:modes}. The $q$(prerec) curves end near $t = 15$,
where the norm of the state decreases below the threshold $10^{-6}$ defined in Sec.~\ref{subsec:operator-state}. [Associated dataset available at \url{http://dx.doi.org/10.5281/zenodo.24718716}]\cite{kanda2026data}}
\end{figure*}

At $k = 0.8$, the field of the closed system departs from the kinetic decay before the end of the run
(Fig.~\ref{fig:efield}b in Sec.~\ref{subsec:res-trajectory}), and the full window contains
the recurrence (Sec.~\ref{subsec:training-data}).  Here we apply the operator test of
Sec.~\ref{subsec:res-operator-trajectory} along the trajectories of the
$q$(full) and $q$(prerec) closures. The aim is to determine which
modes carry the field and why the field departs. Figure~\ref{fig:app-traj-k08} follows
the layout of Fig.~\ref{fig:modes}, with $q$(prerec) as dashed lines.

During the transient, the operator behaves similarly to the operator at $k = 0.5$
(Fig.~\ref{fig:modes}). In Fig.~\ref{fig:app-traj-k08}a, the amplitude of the entropy mode decreases rapidly, because the damping rate
$\gamma_E$ of the entropy mode in Fig.~\ref{fig:app-traj-k08}b is strongly negative during the first few time
units. Between $t \approx 3$ and $8$, the
Langmuir damping rates oscillate around $\gamma_{\mathrm{kin}}$ in Fig.~\ref{fig:app-traj-k08}c. In Figs.~\ref{fig:app-traj-k08}d and \ref{fig:app-traj-k08}e, the learned Langmuir eigenvectors approach the kinetic ones, with angles of
nearly $0^\circ$ at $t \approx 4$. The entropy fraction of the state in Fig.~\ref{fig:app-traj-k08}f also decreases rapidly.

After $t \approx 10$, however, the operator converges to a weaker
Langmuir damping. This damping is weaker than $\gamma_{\mathrm{kin}}$ by about one fifth for
$q$(full) (Fig.~\ref{fig:app-traj-k08}c). The learned Langmuir eigenvectors also remain a few
degrees away from the kinetic ones (Figs.~\ref{fig:app-traj-k08}d and e). At the same time, the amplitude of the entropy mode stops
decreasing at about $10^{-3}$ of the initial field, far above the phase-mixing
decay, and then grows (Figs.~\ref{fig:app-traj-k08}a and f).
The amplitude of the $L^+$ mode then decays more slowly than at the kinetic rate and
becomes smaller than that of the entropy mode near $t \approx 11$
(Fig.~\ref{fig:app-traj-k08}a). This crossing occurs at about the time when the field of the
closed system departs from the kinetic decay.

After this time, the entropy mode carries the field. Its damping rate $\gamma_E$
converges to a small positive value for $q$(full)
(Fig.~\ref{fig:app-traj-k08}b). As a result, the field grows (Fig.~\ref{fig:efield}b).
The sign of $\gamma_E$ after the transient, however, depends on the training.
Two closures retrained with the same data and settings yield a negative value.
Both retrained closures retain the weaker Langmuir damping. The growth of the field is
not reproduced when the closure is retrained.

The pre-recurrence closures separate the two contributions to the departure
(dashed lines in Fig.~\ref{fig:app-traj-k08}). After the transient, their Langmuir damping
remains at $\gamma_{\mathrm{kin}}$, and their learned Langmuir eigenvectors remain
within a fraction of a degree of the kinetic ones (not shown). The amplitude
of their entropy mode, however, also stops decreasing, at a few times $10^{-4}$ of the
initial field for $q$(prerec), and then
decays only slowly, because $\gamma_E$ is negative but much smaller in magnitude than
$\gamma_{\mathrm{kin}}$. The amplitude of the $L^+$ mode, which decays at the kinetic rate, decreases
below that of the entropy mode near $t \approx 15$. The field of the closed system departs from the kinetic decay a
few time units later (Sec.~\ref{subsec:res-trajectory}) and then decays slowly
(Fig.~\ref{fig:efield}b). These results suggest that the entropy mode alone is sufficient to cause the
field to depart, even when the Langmuir damping rate equals the kinetic rate.

The departure at $k = 0.8$ therefore has two contributions. First, the Langmuir
damping of the operator weakens, and this weakening depends on the training data
(Sec.~\ref{subsec:disc-technical}). Second, the entropy mode, which the closure
damps far less than phase mixing does, carries the field once the Langmuir part
has decayed (Sec.~\ref{subsec:disc-entropy}). The pre-recurrence closures lack the first contribution and still depart, which indicates
that the second contribution alone is sufficient. This result supports the statement of
Sec.~\ref{subsec:res-operator-trajectory} that, in addition to the initial
transient, the entropy fraction of the state explains the departure.

\section{Trajectory test at the training states}
\label{app:ladder}

\begin{figure*}[tbp]
\centering
\includegraphics[width=\textwidth]{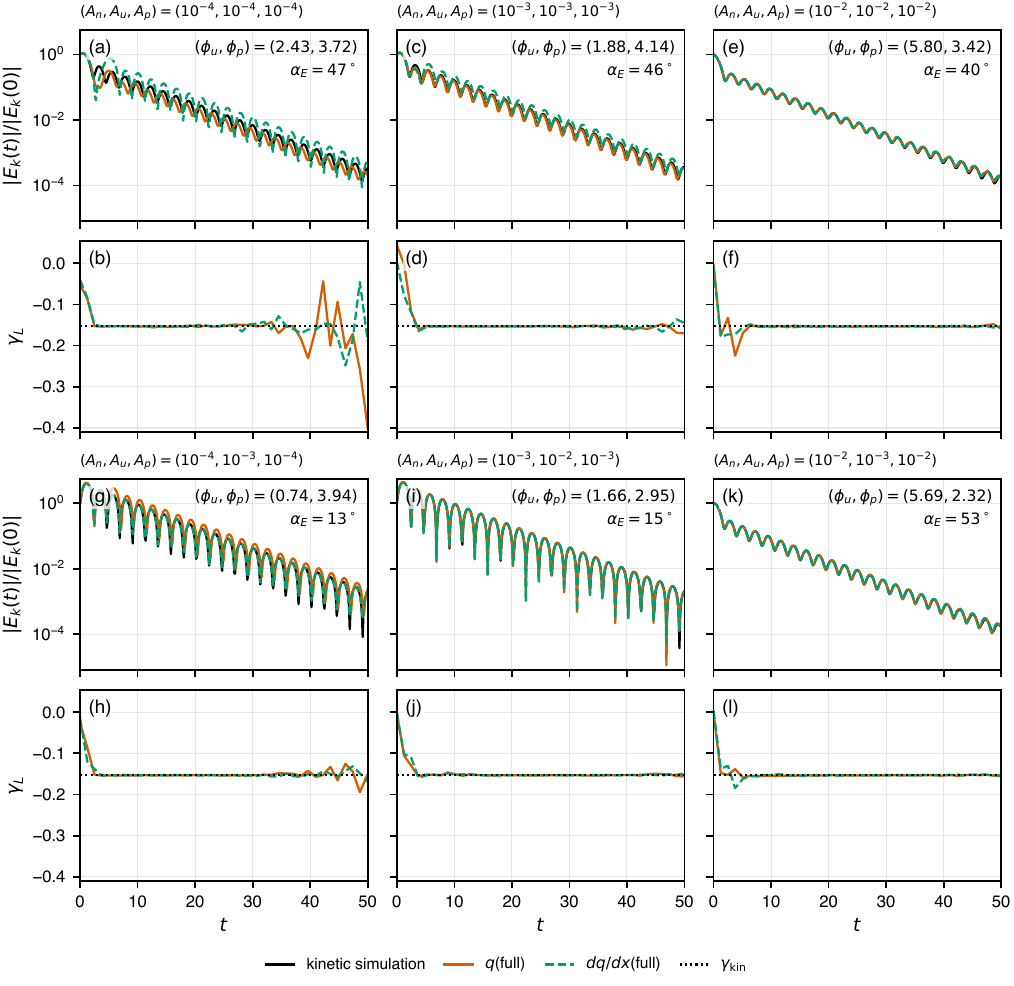}
\caption{\label{fig:app-ladder}The two tests from the same states at
$k = 0.5$. Each state has two panels. The upper panel is the electric-field
amplitude $|E_k(t)|$ of the closed system, normalized by its initial value, for
$q$(full), $dq/dx$(full) and the kinetic simulation. The lower panel is
the damping rate
$\gamma_L$, the average over $L^+$ and $L^-$ (Sec.~\ref{subsec:operator-state}), of the operator along the trajectory of the kinetic simulation,
with the kinetic rate $\gamma_{\mathrm{kin}}$ as a dotted line. Each state is the phase pair
$(\phi_u, \phi_p)$ of its combination with the largest $\alpha_E$. The phase pair of the
kinetic simulation and its angle $\alpha_E$ are given in each upper panel.  Top row, (a)--(f), the
combinations with $A_n = A_u = A_p$ at $10^{-4}$, $10^{-3}$ and $10^{-2}$.
Bottom row, (g)--(l), two combinations with unequal amplitudes,
$(A_n, A_u, A_p) = (10^{-4}, 10^{-3}, 10^{-4})$ and
$(10^{-3}, 10^{-2}, 10^{-3})$, followed by a third combination,
$(10^{-2}, 10^{-3}, 10^{-2})$. [Associated dataset available at \url{http://dx.doi.org/10.5281/zenodo.24718716}]\cite{kanda2026data}}
\end{figure*}

Figure~\ref{fig:app-ladder} compares the two tests at six of the
27 amplitude combinations, which are the three with $A_n = A_u = A_p$ and three others.
The upper
panel for each combination contains the trajectory test of the $q$(full) and $dq/dx$(full) closures
from the state of the combination with the
largest entropy part, i.e., the largest $\alpha_E$. Within most combinations, the operator departs further from
kinetic theory at a larger $\alpha_E$ (Sec.~\ref{subsec:res-prescribed}). The
lower panel gives the operator test of the same two closures along the trajectory of the kinetic simulation
from the same state.

At the equal amplitudes $10^{-4}$ and $10^{-3}$, at least one
ML closure yields a field that departs from the
kinetic field in Figs.~\ref{fig:app-ladder}a and \ref{fig:app-ladder}c. At $10^{-2}$, the field of the closed system agrees with the kinetic field in Fig.~\ref{fig:app-ladder}e.
The combinations with unequal amplitudes show the same contrast. In Fig.~\ref{fig:app-ladder}g, the field departs at
$(A_n, A_u, A_p) = (10^{-4}, 10^{-3}, 10^{-4})$, whereas it agrees with the
kinetic field at the two combinations with an amplitude of $10^{-2}$ in Figs.~\ref{fig:app-ladder}i and k.
Over the three combinations with all amplitudes below $10^{-2}$, the departure reaches up to about a factor of 2.5.

The lower panels (b), (d), (f), (h), (j) and (l) share one pattern. At $t = 0$, the damping rate $\gamma_L$ differs from
$\gamma_{\mathrm{kin}}$ and is much weaker, or positive at some states. The errors at these states in
Fig.~\ref{fig:ongrid} are also consistent with this departure. The rate $\gamma_L$ approaches $\gamma_{\mathrm{kin}}$ within about five time
units, after one or two oscillations, when phase mixing has removed most of
the entropy part of the kinetic state. Late in the runs of (b), (d) and (h), the norm of
the kinetic state decreases below about $10^{-6}$. Along these kinetic trajectories, unlike along the trajectories of the closed system, such states are not excluded. At these times, the derivatives
reach the level of the rounding error (Sec.~\ref{subsec:operator-state}), and $\gamma_L$ thus scatters about $\gamma_{\mathrm{kin}}$.
The operator departs from kinetic theory at the
start of each run and agrees with it afterward, as it does along the trajectory of the closed system
(Fig.~\ref{fig:modes}). Figure~\ref{fig:app-ladder} supports the statement that the
closure fails the operator test at states where it passes the trajectory test, which are the states of
the three combinations of larger amplitude 
(Secs.~\ref{subsec:res-prescribed} and \ref{subsec:disc-entropy}).

\section{\texorpdfstring{Operator test of the $dq/dx$(full) closure at prescribed states}{Operator test of the dq/dx(full) closure at prescribed states}}
\label{app:dqdx}

\begin{figure}[tbp]
\centering
\includegraphics[width=\columnwidth]{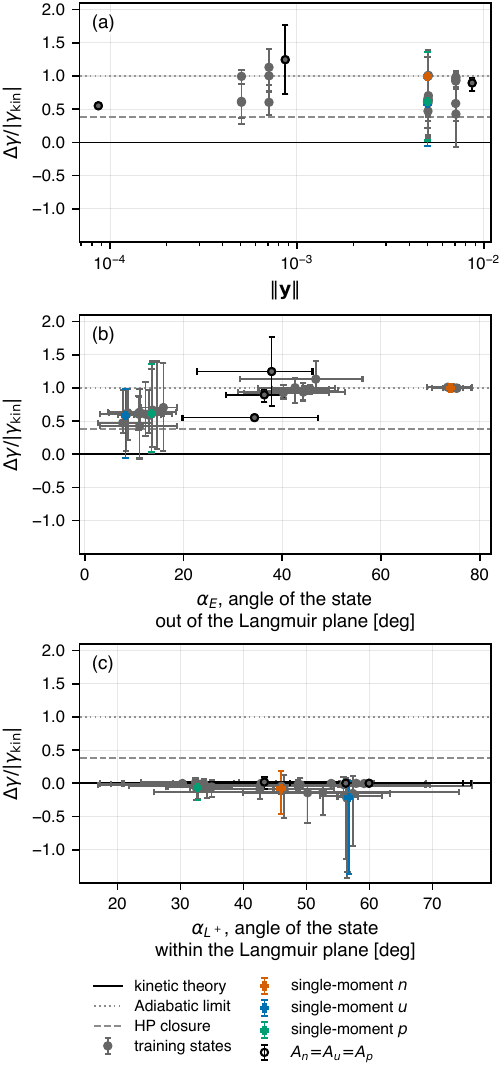}
\caption{\label{fig:app-ongrid-dqdx}As Fig.~\ref{fig:ongrid}, for the
$dq/dx$(full) closure. [Associated dataset available at \url{http://dx.doi.org/10.5281/zenodo.24718716}]\cite{kanda2026data}}
\end{figure}
\begin{figure}[tbp]
\centering
\includegraphics[width=\columnwidth]{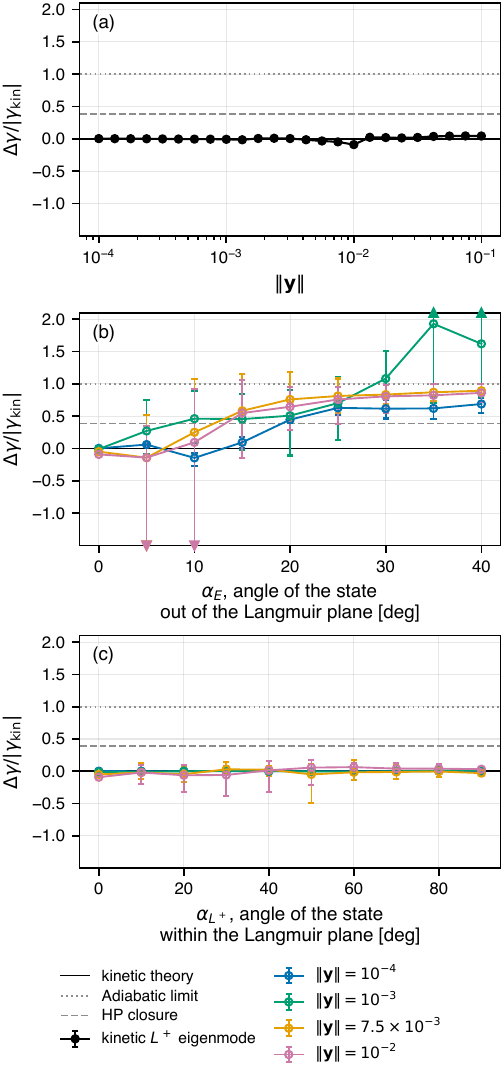}
\caption{\label{fig:app-matched-dqdx}As Fig.~\ref{fig:matched}, for the
$dq/dx$(full) closure. [Associated dataset available at \url{http://dx.doi.org/10.5281/zenodo.24718716}]\cite{kanda2026data}}
\end{figure}

Figures~\ref{fig:app-ongrid-dqdx} and \ref{fig:app-matched-dqdx} repeat
Figs.~\ref{fig:ongrid} and \ref{fig:matched} for the $dq/dx$(full)
closure, which predicts the spatial derivative of the heat flux instead of the
heat flux itself. The two targets enter the operator
in different ways (Sec.~\ref{subsec:operator-state}). These figures test
whether the contrast of Sec.~\ref{subsec:res-prescribed} depends on this choice.
In Fig.~\ref{fig:app-ongrid-dqdx}a, the error at the training states again
lies between about 0.4 and 1.3 at every combination. The error increases with $\alpha_E$ in Fig.~\ref{fig:app-ongrid-dqdx}b, as in Fig.~\ref{fig:ongrid}b.
For the states with the entropy part removed, the error at every combination lies within about 0.2 of zero in Fig.~\ref{fig:app-ongrid-dqdx}c. In Fig.~\ref{fig:app-matched-dqdx}a, along
the kinetic $L^+$ eigenmode, the error is within about
0.02 of zero up to $\lVert\mathbf{y}\rVert \approx 3\times10^{-3}$ and within about 0.1 up to
$10^{-1}$. For the eigenmode rotated out of the Langmuir plane in Fig.~\ref{fig:app-matched-dqdx}b, the error increases from about zero to between about 0.7
and 0.9 at $40^\circ$ at three of the four amplitudes.
At $10^{-3}$, the error at $40^\circ$ reaches about 1.6. For the eigenmode rotated within the plane, the mean error lies within about
0.1 of zero in Fig.~\ref{fig:app-matched-dqdx}c. 
These figures therefore indicate that the contrast of
Sec.~\ref{subsec:res-prescribed}, a damping-rate error that increases with $\alpha_E$ and remains close to zero
in the Langmuir plane, does not depend on whether FNO predicts
$q$ or $dq/dx$.

\begin{acknowledgments}
The computer simulations and machine learning were performed on the A-KDK computer system at the Research Institute for Sustainable Humanosphere, Kyoto University.
\end{acknowledgments}

\section*{Author Declarations}
\subsection*{Conflict of Interest}
The authors have no conflicts to disclose.

\section*{Data Availability}
The trained FNO closures and the \gkeyll{} simulation data used to train them, together with
the \gkeyll{} input files, are openly available in Zenodo at
\url{https://doi.org/10.5281/zenodo.24718716}~(Ref.~\onlinecite{kanda2026data}). The analysis code is available from the
corresponding author upon reasonable request.

\vspace{2cm} %


\begin{thebibliography}{28}%
\makeatletter
\providecommand \@ifxundefined [1]{%
 \@ifx{#1\undefined}
}%
\providecommand \@ifnum [1]{%
 \ifnum #1\expandafter \@firstoftwo
 \else \expandafter \@secondoftwo
 \fi
}%
\providecommand \@ifx [1]{%
 \ifx #1\expandafter \@firstoftwo
 \else \expandafter \@secondoftwo
 \fi
}%
\providecommand \natexlab [1]{#1}%
\providecommand \enquote  [1]{``#1''}%
\providecommand \bibnamefont  [1]{#1}%
\providecommand \bibfnamefont [1]{#1}%
\providecommand \citenamefont [1]{#1}%
\providecommand \href@noop [0]{\@secondoftwo}%
\providecommand \href [0]{\begingroup \@sanitize@url \@href}%
\providecommand \@href[1]{\@@startlink{#1}\@@href}%
\providecommand \@@href[1]{\endgroup#1\@@endlink}%
\providecommand \@sanitize@url [0]{\catcode `\\12\catcode `\$12\catcode
  `\&12\catcode `\#12\catcode `\^12\catcode `\_12\catcode `\%12\relax}%
\providecommand \@@startlink[1]{}%
\providecommand \@@endlink[0]{}%
\providecommand \url  [0]{\begingroup\@sanitize@url \@url }%
\providecommand \@url [1]{\endgroup\@href {#1}{\urlprefix }}%
\providecommand \urlprefix  [0]{URL }%
\providecommand \Eprint [0]{\href }%
\providecommand \doibase [0]{https://doi.org/}%
\providecommand \selectlanguage [0]{\@gobble}%
\providecommand \bibinfo  [0]{\@secondoftwo}%
\providecommand \bibfield  [0]{\@secondoftwo}%
\providecommand \translation [1]{[#1]}%
\providecommand \BibitemOpen [0]{}%
\providecommand \bibitemStop [0]{}%
\providecommand \bibitemNoStop [0]{.\EOS\space}%
\providecommand \EOS [0]{\spacefactor3000\relax}%
\providecommand \BibitemShut  [1]{\csname bibitem#1\endcsname}%
\let\auto@bib@innerbib\@empty
%
\bibitem [{\citenamefont {Hammett}\ and\ \citenamefont
  {Perkins}(1990)}]{hammett1990closure}%
  \BibitemOpen
  \bibfield  {author} {\bibinfo {author} {\bibfnamefont {G.~W.}\ \bibnamefont
  {Hammett}}\ and\ \bibinfo {author} {\bibfnamefont {F.~W.}\ \bibnamefont
  {Perkins}},\ }\bibfield  {title} {\enquote {\bibinfo {title} {Fluid moment
  models for {Landau} damping with application to the ion-temperature-gradient
  instability},}\ }\href {https://doi.org/10.1103/PhysRevLett.64.3019}
  {\bibfield  {journal} {\bibinfo  {journal} {Physical Review Letters}\
  }\textbf {\bibinfo {volume} {64}},\ \bibinfo {pages} {3019--3022} (\bibinfo
  {year} {1990})}\BibitemShut {NoStop}%
\bibitem [{\citenamefont {Hammett}, \citenamefont {Dorland},\ and\
  \citenamefont {Perkins}(1992)}]{hammett1992fluid}%
  \BibitemOpen
  \bibfield  {author} {\bibinfo {author} {\bibfnamefont {G.~W.}\ \bibnamefont
  {Hammett}}, \bibinfo {author} {\bibfnamefont {W.}~\bibnamefont {Dorland}},\
  and\ \bibinfo {author} {\bibfnamefont {F.~W.}\ \bibnamefont {Perkins}},\
  }\bibfield  {title} {\enquote {\bibinfo {title} {Fluid models of phase
  mixing, {Landau} damping, and nonlinear gyrokinetic dynamics},}\ }\href
  {https://doi.org/10.1063/1.860014} {\bibfield  {journal} {\bibinfo  {journal}
  {Physics of Fluids B}\ }\textbf {\bibinfo {volume} {4}},\ \bibinfo {pages}
  {2052--2061} (\bibinfo {year} {1992})}\BibitemShut {NoStop}%
\bibitem [{\citenamefont {Snyder}, \citenamefont {Hammett},\ and\ \citenamefont
  {Dorland}(1997)}]{snyder1997landau}%
  \BibitemOpen
  \bibfield  {author} {\bibinfo {author} {\bibfnamefont {P.~B.}\ \bibnamefont
  {Snyder}}, \bibinfo {author} {\bibfnamefont {G.~W.}\ \bibnamefont
  {Hammett}},\ and\ \bibinfo {author} {\bibfnamefont {W.}~\bibnamefont
  {Dorland}},\ }\bibfield  {title} {\enquote {\bibinfo {title} {{L}andau fluid
  models of collisionless magnetohydrodynamics},}\ }\href
  {https://doi.org/10.1063/1.872517} {\bibfield  {journal} {\bibinfo  {journal}
  {Physics of Plasmas}\ }\textbf {\bibinfo {volume} {4}},\ \bibinfo {pages}
  {3974--3985} (\bibinfo {year} {1997})}\BibitemShut {NoStop}%
\bibitem [{\citenamefont {Goswami}, \citenamefont {Passot},\ and\ \citenamefont
  {Sulem}(2005)}]{goswami2005landau}%
  \BibitemOpen
  \bibfield  {author} {\bibinfo {author} {\bibfnamefont {P.}~\bibnamefont
  {Goswami}}, \bibinfo {author} {\bibfnamefont {T.}~\bibnamefont {Passot}},\
  and\ \bibinfo {author} {\bibfnamefont {P.~L.}\ \bibnamefont {Sulem}},\
  }\bibfield  {title} {\enquote {\bibinfo {title} {A {L}andau fluid model for
  warm collisionless plasmas},}\ }\href {https://doi.org/10.1063/1.2096582}
  {\bibfield  {journal} {\bibinfo  {journal} {Physics of Plasmas}\ }\textbf
  {\bibinfo {volume} {12}},\ \bibinfo {pages} {102109} (\bibinfo {year}
  {2005})}\BibitemShut {NoStop}%
\bibitem [{\citenamefont {Jikei}\ and\ \citenamefont
  {Amano}(2021)}]{jikei2021nonlocal}%
  \BibitemOpen
  \bibfield  {author} {\bibinfo {author} {\bibfnamefont {T.}~\bibnamefont
  {Jikei}}\ and\ \bibinfo {author} {\bibfnamefont {T.}~\bibnamefont {Amano}},\
  }\bibfield  {title} {\enquote {\bibinfo {title} {A non-local fluid closure
  for modeling cyclotron resonance in collisionless magnetized plasmas},}\
  }\href {https://doi.org/10.1063/5.0045335} {\bibfield  {journal} {\bibinfo
  {journal} {Physics of Plasmas}\ }\textbf {\bibinfo {volume} {28}},\ \bibinfo
  {pages} {042105} (\bibinfo {year} {2021})}\BibitemShut {NoStop}%
\bibitem [{\citenamefont {Jikei}\ and\ \citenamefont
  {Amano}(2022)}]{jikei2022critical}%
  \BibitemOpen
  \bibfield  {author} {\bibinfo {author} {\bibfnamefont {T.}~\bibnamefont
  {Jikei}}\ and\ \bibinfo {author} {\bibfnamefont {T.}~\bibnamefont {Amano}},\
  }\bibfield  {title} {\enquote {\bibinfo {title} {Critical comparison of
  collisionless fluid models: Nonlinear simulations of parallel firehose
  instability},}\ }\href {https://doi.org/10.1063/5.0077064} {\bibfield
  {journal} {\bibinfo  {journal} {Physics of Plasmas}\ }\textbf {\bibinfo
  {volume} {29}},\ \bibinfo {pages} {022102} (\bibinfo {year}
  {2022})}\BibitemShut {NoStop}%
\bibitem [{\citenamefont {Hunana}\ \emph
  {et~al.}(2019{\natexlab{a}})\citenamefont {Hunana}, \citenamefont {Tenerani},
  \citenamefont {Zank}, \citenamefont {Khomenko}, \citenamefont {Goldstein},
  \citenamefont {Webb}, \citenamefont {Cally}, \citenamefont {Collados},
  \citenamefont {Velli},\ and\ \citenamefont
  {Adhikari}}]{hunana2019introductory}%
  \BibitemOpen
  \bibfield  {author} {\bibinfo {author} {\bibfnamefont {P.}~\bibnamefont
  {Hunana}}, \bibinfo {author} {\bibfnamefont {A.}~\bibnamefont {Tenerani}},
  \bibinfo {author} {\bibfnamefont {G.~P.}\ \bibnamefont {Zank}}, \bibinfo
  {author} {\bibfnamefont {E.}~\bibnamefont {Khomenko}}, \bibinfo {author}
  {\bibfnamefont {M.~L.}\ \bibnamefont {Goldstein}}, \bibinfo {author}
  {\bibfnamefont {G.~M.}\ \bibnamefont {Webb}}, \bibinfo {author}
  {\bibfnamefont {P.~S.}\ \bibnamefont {Cally}}, \bibinfo {author}
  {\bibfnamefont {M.}~\bibnamefont {Collados}}, \bibinfo {author}
  {\bibfnamefont {M.}~\bibnamefont {Velli}},\ and\ \bibinfo {author}
  {\bibfnamefont {L.}~\bibnamefont {Adhikari}},\ }\bibfield  {title} {\enquote
  {\bibinfo {title} {An introductory guide to fluid models with anisotropic
  temperatures. {P}art 1. {CGL} description and collisionless fluid
  hierarchy},}\ }\href {https://doi.org/10.1017/S0022377819000801} {\bibfield
  {journal} {\bibinfo  {journal} {Journal of Plasma Physics}\ }\textbf
  {\bibinfo {volume} {85}},\ \bibinfo {pages} {205850602} (\bibinfo {year}
  {2019}{\natexlab{a}})}\BibitemShut {NoStop}%
\bibitem [{\citenamefont {Hunana}\ \emph
  {et~al.}(2019{\natexlab{b}})\citenamefont {Hunana}, \citenamefont {Tenerani},
  \citenamefont {Zank}, \citenamefont {Goldstein}, \citenamefont {Webb},
  \citenamefont {Khomenko}, \citenamefont {Collados}, \citenamefont {Cally},
  \citenamefont {Adhikari},\ and\ \citenamefont {Velli}}]{hunana2019kinetic}%
  \BibitemOpen
  \bibfield  {author} {\bibinfo {author} {\bibfnamefont {P.}~\bibnamefont
  {Hunana}}, \bibinfo {author} {\bibfnamefont {A.}~\bibnamefont {Tenerani}},
  \bibinfo {author} {\bibfnamefont {G.~P.}\ \bibnamefont {Zank}}, \bibinfo
  {author} {\bibfnamefont {M.~L.}\ \bibnamefont {Goldstein}}, \bibinfo {author}
  {\bibfnamefont {G.~M.}\ \bibnamefont {Webb}}, \bibinfo {author}
  {\bibfnamefont {E.}~\bibnamefont {Khomenko}}, \bibinfo {author}
  {\bibfnamefont {M.}~\bibnamefont {Collados}}, \bibinfo {author}
  {\bibfnamefont {P.~S.}\ \bibnamefont {Cally}}, \bibinfo {author}
  {\bibfnamefont {L.}~\bibnamefont {Adhikari}},\ and\ \bibinfo {author}
  {\bibfnamefont {M.}~\bibnamefont {Velli}},\ }\bibfield  {title} {\enquote
  {\bibinfo {title} {An introductory guide to fluid models with anisotropic
  temperatures. {P}art 2. {K}inetic theory, {P}ad\'{e} approximants and
  {L}andau fluid closures},}\ }\href
  {https://doi.org/10.1017/S0022377819000850} {\bibfield  {journal} {\bibinfo
  {journal} {Journal of Plasma Physics}\ }\textbf {\bibinfo {volume} {85}},\
  \bibinfo {pages} {205850603} (\bibinfo {year}
  {2019}{\natexlab{b}})}\BibitemShut {NoStop}%
\bibitem [{\citenamefont {Sharma}\ \emph {et~al.}(2006)\citenamefont {Sharma},
  \citenamefont {Hammett}, \citenamefont {Quataert},\ and\ \citenamefont
  {Stone}}]{sharma2006shearing}%
  \BibitemOpen
  \bibfield  {author} {\bibinfo {author} {\bibfnamefont {P.}~\bibnamefont
  {Sharma}}, \bibinfo {author} {\bibfnamefont {G.~W.}\ \bibnamefont {Hammett}},
  \bibinfo {author} {\bibfnamefont {E.}~\bibnamefont {Quataert}},\ and\
  \bibinfo {author} {\bibfnamefont {J.~M.}\ \bibnamefont {Stone}},\ }\bibfield
  {title} {\enquote {\bibinfo {title} {Shearing box simulations of the {MRI} in
  a collisionless plasma},}\ }\href {https://doi.org/10.1086/498405} {\bibfield
   {journal} {\bibinfo  {journal} {The Astrophysical Journal}\ }\textbf
  {\bibinfo {volume} {637}},\ \bibinfo {pages} {952--967} (\bibinfo {year}
  {2006})}\BibitemShut {NoStop}%
\bibitem [{\citenamefont {Wang}\ \emph {et~al.}(2015)\citenamefont {Wang},
  \citenamefont {Hakim}, \citenamefont {Bhattacharjee},\ and\ \citenamefont
  {Germaschewski}}]{wang2015comparison}%
  \BibitemOpen
  \bibfield  {author} {\bibinfo {author} {\bibfnamefont {L.}~\bibnamefont
  {Wang}}, \bibinfo {author} {\bibfnamefont {A.~H.}\ \bibnamefont {Hakim}},
  \bibinfo {author} {\bibfnamefont {A.}~\bibnamefont {Bhattacharjee}},\ and\
  \bibinfo {author} {\bibfnamefont {K.}~\bibnamefont {Germaschewski}},\
  }\bibfield  {title} {\enquote {\bibinfo {title} {Comparison of multi-fluid
  moment models with particle-in-cell simulations of collisionless magnetic
  reconnection},}\ }\href {https://doi.org/10.1063/1.4906063} {\bibfield
  {journal} {\bibinfo  {journal} {Physics of Plasmas}\ }\textbf {\bibinfo
  {volume} {22}},\ \bibinfo {pages} {012108} (\bibinfo {year}
  {2015})}\BibitemShut {NoStop}%
\bibitem [{\citenamefont {Ng}\ \emph {et~al.}(2017)\citenamefont {Ng},
  \citenamefont {Hakim}, \citenamefont {Bhattacharjee}, \citenamefont
  {Stanier},\ and\ \citenamefont {Daughton}}]{ng2017simulations}%
  \BibitemOpen
  \bibfield  {author} {\bibinfo {author} {\bibfnamefont {J.}~\bibnamefont
  {Ng}}, \bibinfo {author} {\bibfnamefont {A.}~\bibnamefont {Hakim}}, \bibinfo
  {author} {\bibfnamefont {A.}~\bibnamefont {Bhattacharjee}}, \bibinfo {author}
  {\bibfnamefont {A.}~\bibnamefont {Stanier}},\ and\ \bibinfo {author}
  {\bibfnamefont {W.}~\bibnamefont {Daughton}},\ }\bibfield  {title} {\enquote
  {\bibinfo {title} {Simulations of anti-parallel reconnection using a nonlocal
  heat flux closure},}\ }\href {https://doi.org/10.1063/1.4993195} {\bibfield
  {journal} {\bibinfo  {journal} {Physics of Plasmas}\ }\textbf {\bibinfo
  {volume} {24}},\ \bibinfo {pages} {082112} (\bibinfo {year}
  {2017})}\BibitemShut {NoStop}%
\bibitem [{\citenamefont {Dong}\ \emph {et~al.}(2019)\citenamefont {Dong},
  \citenamefont {Wang}, \citenamefont {Hakim}, \citenamefont {Bhattacharjee},
  \citenamefont {Slavin}, \citenamefont {DiBraccio},\ and\ \citenamefont
  {Germaschewski}}]{dong2019global}%
  \BibitemOpen
  \bibfield  {author} {\bibinfo {author} {\bibfnamefont {C.}~\bibnamefont
  {Dong}}, \bibinfo {author} {\bibfnamefont {L.}~\bibnamefont {Wang}}, \bibinfo
  {author} {\bibfnamefont {A.}~\bibnamefont {Hakim}}, \bibinfo {author}
  {\bibfnamefont {A.}~\bibnamefont {Bhattacharjee}}, \bibinfo {author}
  {\bibfnamefont {J.~A.}\ \bibnamefont {Slavin}}, \bibinfo {author}
  {\bibfnamefont {G.~A.}\ \bibnamefont {DiBraccio}},\ and\ \bibinfo {author}
  {\bibfnamefont {K.}~\bibnamefont {Germaschewski}},\ }\bibfield  {title}
  {\enquote {\bibinfo {title} {Global ten-moment multifluid simulations of the
  solar wind interaction with {M}ercury: From the planetary conducting core to
  the dynamic magnetosphere},}\ }\href {https://doi.org/10.1029/2019GL083180}
  {\bibfield  {journal} {\bibinfo  {journal} {Geophysical Research Letters}\
  }\textbf {\bibinfo {volume} {46}},\ \bibinfo {pages} {11584--11596} (\bibinfo
  {year} {2019})}\BibitemShut {NoStop}%
\bibitem [{\citenamefont {Ma}\ \emph {et~al.}(2020)\citenamefont {Ma},
  \citenamefont {Zhu}, \citenamefont {Xu},\ and\ \citenamefont
  {Wang}}]{ma2020machine}%
  \BibitemOpen
  \bibfield  {author} {\bibinfo {author} {\bibfnamefont {C.}~\bibnamefont
  {Ma}}, \bibinfo {author} {\bibfnamefont {B.}~\bibnamefont {Zhu}}, \bibinfo
  {author} {\bibfnamefont {X.-Q.}\ \bibnamefont {Xu}},\ and\ \bibinfo {author}
  {\bibfnamefont {W.}~\bibnamefont {Wang}},\ }\bibfield  {title} {\enquote
  {\bibinfo {title} {Machine learning surrogate models for {L}andau fluid
  closure},}\ }\href {https://doi.org/10.1063/1.5129158} {\bibfield  {journal}
  {\bibinfo  {journal} {Physics of Plasmas}\ }\textbf {\bibinfo {volume}
  {27}},\ \bibinfo {pages} {042502} (\bibinfo {year} {2020})}\BibitemShut
  {NoStop}%
\bibitem [{\citenamefont {Maulik}\ \emph {et~al.}(2020)\citenamefont {Maulik},
  \citenamefont {Garland}, \citenamefont {Burby}, \citenamefont {Tang},\ and\
  \citenamefont {Balaprakash}}]{maulik2020neural}%
  \BibitemOpen
  \bibfield  {author} {\bibinfo {author} {\bibfnamefont {R.}~\bibnamefont
  {Maulik}}, \bibinfo {author} {\bibfnamefont {N.~A.}\ \bibnamefont {Garland}},
  \bibinfo {author} {\bibfnamefont {J.~W.}\ \bibnamefont {Burby}}, \bibinfo
  {author} {\bibfnamefont {X.-Z.}\ \bibnamefont {Tang}},\ and\ \bibinfo
  {author} {\bibfnamefont {P.}~\bibnamefont {Balaprakash}},\ }\bibfield
  {title} {\enquote {\bibinfo {title} {Neural network representability of fully
  ionized plasma fluid model closures},}\ }\href
  {https://doi.org/10.1063/5.0006457} {\bibfield  {journal} {\bibinfo
  {journal} {Physics of Plasmas}\ }\textbf {\bibinfo {volume} {27}},\ \bibinfo
  {pages} {072106} (\bibinfo {year} {2020})}\BibitemShut {NoStop}%
\bibitem [{\citenamefont {Cheng}\ \emph {et~al.}(2023)\citenamefont {Cheng},
  \citenamefont {Fu}, \citenamefont {Wang}, \citenamefont {Dong}, \citenamefont
  {Jin}, \citenamefont {Jiang}, \citenamefont {Ma}, \citenamefont {Qin},\ and\
  \citenamefont {Liu}}]{cheng2023data}%
  \BibitemOpen
  \bibfield  {author} {\bibinfo {author} {\bibfnamefont {W.}~\bibnamefont
  {Cheng}}, \bibinfo {author} {\bibfnamefont {H.}~\bibnamefont {Fu}}, \bibinfo
  {author} {\bibfnamefont {L.}~\bibnamefont {Wang}}, \bibinfo {author}
  {\bibfnamefont {C.}~\bibnamefont {Dong}}, \bibinfo {author} {\bibfnamefont
  {Y.}~\bibnamefont {Jin}}, \bibinfo {author} {\bibfnamefont {M.}~\bibnamefont
  {Jiang}}, \bibinfo {author} {\bibfnamefont {J.}~\bibnamefont {Ma}}, \bibinfo
  {author} {\bibfnamefont {Y.}~\bibnamefont {Qin}},\ and\ \bibinfo {author}
  {\bibfnamefont {K.}~\bibnamefont {Liu}},\ }\bibfield  {title} {\enquote
  {\bibinfo {title} {Data-driven, multi-moment fluid modeling of {L}andau
  damping},}\ }\href {https://doi.org/10.1016/j.cpc.2022.108538} {\bibfield
  {journal} {\bibinfo  {journal} {Computer Physics Communications}\ }\textbf
  {\bibinfo {volume} {282}},\ \bibinfo {pages} {108538} (\bibinfo {year}
  {2023})}\BibitemShut {NoStop}%
\bibitem [{\citenamefont {Qin}\ \emph {et~al.}(2023)\citenamefont {Qin},
  \citenamefont {Ma}, \citenamefont {Jiang}, \citenamefont {Dong},
  \citenamefont {Fu}, \citenamefont {Wang}, \citenamefont {Cheng},\ and\
  \citenamefont {Jin}}]{qin2023data}%
  \BibitemOpen
  \bibfield  {author} {\bibinfo {author} {\bibfnamefont {Y.}~\bibnamefont
  {Qin}}, \bibinfo {author} {\bibfnamefont {J.}~\bibnamefont {Ma}}, \bibinfo
  {author} {\bibfnamefont {M.}~\bibnamefont {Jiang}}, \bibinfo {author}
  {\bibfnamefont {C.}~\bibnamefont {Dong}}, \bibinfo {author} {\bibfnamefont
  {H.}~\bibnamefont {Fu}}, \bibinfo {author} {\bibfnamefont {L.}~\bibnamefont
  {Wang}}, \bibinfo {author} {\bibfnamefont {W.}~\bibnamefont {Cheng}},\ and\
  \bibinfo {author} {\bibfnamefont {Y.}~\bibnamefont {Jin}},\ }\bibfield
  {title} {\enquote {\bibinfo {title} {Data-driven modeling of {L}andau damping
  by physics-informed neural networks},}\ }\href
  {https://doi.org/10.1103/PhysRevResearch.5.033079} {\bibfield  {journal}
  {\bibinfo  {journal} {Physical Review Research}\ }\textbf {\bibinfo {volume}
  {5}},\ \bibinfo {pages} {033079} (\bibinfo {year} {2023})}\BibitemShut
  {NoStop}%
\bibitem [{\citenamefont {Barbour}\ \emph {et~al.}(2025)\citenamefont
  {Barbour}, \citenamefont {Dorland}, \citenamefont {Abel},\ and\ \citenamefont
  {Landreman}}]{barbour2025machine}%
  \BibitemOpen
  \bibfield  {author} {\bibinfo {author} {\bibfnamefont {N.}~\bibnamefont
  {Barbour}}, \bibinfo {author} {\bibfnamefont {W.}~\bibnamefont {Dorland}},
  \bibinfo {author} {\bibfnamefont {I.~G.}\ \bibnamefont {Abel}},\ and\
  \bibinfo {author} {\bibfnamefont {M.}~\bibnamefont {Landreman}},\ }\bibfield
  {title} {\enquote {\bibinfo {title} {Machine-learning closure for
  {V}lasov--{P}oisson dynamics in {F}ourier--{H}ermite space},}\ }\href
  {https://doi.org/10.1017/S0022377825100822} {\bibfield  {journal} {\bibinfo
  {journal} {Journal of Plasma Physics}\ }\textbf {\bibinfo {volume} {91}},\
  \bibinfo {pages} {E140} (\bibinfo {year} {2025})}\BibitemShut {NoStop}%
\bibitem [{\citenamefont {Ingelsten}\ \emph {et~al.}(2025)\citenamefont
  {Ingelsten}, \citenamefont {McGrae-Menge}, \citenamefont {Alves},\ and\
  \citenamefont {Pusztai}}]{ingelsten2025data}%
  \BibitemOpen
  \bibfield  {author} {\bibinfo {author} {\bibfnamefont {E.~R.}\ \bibnamefont
  {Ingelsten}}, \bibinfo {author} {\bibfnamefont {M.~C.}\ \bibnamefont
  {McGrae-Menge}}, \bibinfo {author} {\bibfnamefont {E.~P.}\ \bibnamefont
  {Alves}},\ and\ \bibinfo {author} {\bibfnamefont {I.}~\bibnamefont
  {Pusztai}},\ }\bibfield  {title} {\enquote {\bibinfo {title} {Data-driven
  discovery of a heat flux closure for electrostatic plasma phenomena},}\
  }\href {https://doi.org/10.1017/S0022377825000285} {\bibfield  {journal}
  {\bibinfo  {journal} {Journal of Plasma Physics}\ }\textbf {\bibinfo {volume}
  {91}},\ \bibinfo {pages} {E64} (\bibinfo {year} {2025})}\BibitemShut
  {NoStop}%
\bibitem [{\citenamefont {Burles}\ and\ \citenamefont
  {Camporeale}(2026)}]{burles2026machine}%
  \BibitemOpen
  \bibfield  {author} {\bibinfo {author} {\bibfnamefont {S.}~\bibnamefont
  {Burles}}\ and\ \bibinfo {author} {\bibfnamefont {E.}~\bibnamefont
  {Camporeale}},\ }\bibfield  {title} {\enquote {\bibinfo {title} {The machine
  learning approach to moment closure relations for plasma: a review},}\ }\href
  {https://doi.org/10.1017/S0022377826102013} {\bibfield  {journal} {\bibinfo
  {journal} {Journal of Plasma Physics}\ }\textbf {\bibinfo {volume} {92}},\
  \bibinfo {pages} {E100} (\bibinfo {year} {2026})}\BibitemShut {NoStop}%
\bibitem [{\citenamefont {Li}\ \emph {et~al.}(2021)\citenamefont {Li},
  \citenamefont {Kovachki}, \citenamefont {Azizzadenesheli}, \citenamefont
  {Liu}, \citenamefont {Bhattacharya}, \citenamefont {Stuart},\ and\
  \citenamefont {Anandkumar}}]{li2021fourier}%
  \BibitemOpen
  \bibfield  {author} {\bibinfo {author} {\bibfnamefont {Z.}~\bibnamefont
  {Li}}, \bibinfo {author} {\bibfnamefont {N.}~\bibnamefont {Kovachki}},
  \bibinfo {author} {\bibfnamefont {K.}~\bibnamefont {Azizzadenesheli}},
  \bibinfo {author} {\bibfnamefont {B.}~\bibnamefont {Liu}}, \bibinfo {author}
  {\bibfnamefont {K.}~\bibnamefont {Bhattacharya}}, \bibinfo {author}
  {\bibfnamefont {A.}~\bibnamefont {Stuart}},\ and\ \bibinfo {author}
  {\bibfnamefont {A.}~\bibnamefont {Anandkumar}},\ }\href
  {https://arxiv.org/abs/2010.08895} {\enquote {\bibinfo {title} {Fourier
  neural operator for parametric partial differential equations},}\ } (\bibinfo
  {year} {2021}),\ \Eprint {https://arxiv.org/abs/2010.08895} {arXiv:2010.08895
  [cs.LG]} \BibitemShut {NoStop}%
\bibitem [{\citenamefont {Wei}\ \emph {et~al.}(2023)\citenamefont {Wei},
  \citenamefont {Liu}, \citenamefont {Fu}, \citenamefont {Dong},\ and\
  \citenamefont {Wang}}]{wei2023closure}%
  \BibitemOpen
  \bibfield  {author} {\bibinfo {author} {\bibfnamefont {S.}~\bibnamefont
  {Wei}}, \bibinfo {author} {\bibfnamefont {Y.}~\bibnamefont {Liu}}, \bibinfo
  {author} {\bibfnamefont {H.}~\bibnamefont {Fu}}, \bibinfo {author}
  {\bibfnamefont {C.}~\bibnamefont {Dong}},\ and\ \bibinfo {author}
  {\bibfnamefont {L.}~\bibnamefont {Wang}},\ }\bibfield  {title} {\enquote
  {\bibinfo {title} {Data-driven modeling of {Landau} damping by {Fourier}
  neural operator},}\ }in\ \href
  {https://doi.org/10.23919/ACES-China60289.2023.10249492} {\emph {\bibinfo
  {booktitle} {2023 International Applied Computational Electromagnetics
  Society Symposium (ACES-China)}}}\ (\bibinfo {year} {2023})\ pp.\ \bibinfo
  {pages} {1--3}\BibitemShut {NoStop}%
\bibitem [{\citenamefont {Huang}, \citenamefont {Dong},\ and\ \citenamefont
  {Wang}(2025)}]{huang2025learning}%
  \BibitemOpen
  \bibfield  {author} {\bibinfo {author} {\bibfnamefont {Z.}~\bibnamefont
  {Huang}}, \bibinfo {author} {\bibfnamefont {C.}~\bibnamefont {Dong}},\ and\
  \bibinfo {author} {\bibfnamefont {L.}~\bibnamefont {Wang}},\ }\bibfield
  {title} {\enquote {\bibinfo {title} {Machine-learning heat flux closure for
  multi-moment fluid modeling of nonlinear {Landau} damping},}\ }\href
  {https://doi.org/10.1073/pnas.2419073122} {\bibfield  {journal} {\bibinfo
  {journal} {Proceedings of the National Academy of Sciences}\ }\textbf
  {\bibinfo {volume} {122}},\ \bibinfo {pages} {e2419073122} (\bibinfo {year}
  {2025})}\BibitemShut {NoStop}%
\bibitem [{\citenamefont {Je{\ss}}\ \emph {et~al.}(2026)\citenamefont
  {Je{\ss}}, \citenamefont {Lautenbach}, \citenamefont {K{\"o}hne},
  \citenamefont {Miloshevich}, \citenamefont {Schoeffler}, \citenamefont
  {Grauer},\ and\ \citenamefont {Innocenti}}]{jess2026properties}%
  \BibitemOpen
  \bibfield  {author} {\bibinfo {author} {\bibfnamefont {E.}~\bibnamefont
  {Je{\ss}}}, \bibinfo {author} {\bibfnamefont {S.}~\bibnamefont {Lautenbach}},
  \bibinfo {author} {\bibfnamefont {S.}~\bibnamefont {K{\"o}hne}}, \bibinfo
  {author} {\bibfnamefont {G.}~\bibnamefont {Miloshevich}}, \bibinfo {author}
  {\bibfnamefont {K.}~\bibnamefont {Schoeffler}}, \bibinfo {author}
  {\bibfnamefont {R.}~\bibnamefont {Grauer}},\ and\ \bibinfo {author}
  {\bibfnamefont {M.~E.}\ \bibnamefont {Innocenti}},\ }\href@noop {} {\enquote
  {\bibinfo {title} {Properties and challenges of machine learning closures for
  ten-moment fluid models in the case of {L}andau damping},}\ } (\bibinfo
  {year} {2026}),\ \Eprint {https://arxiv.org/abs/2610.23080} {arXiv:2610.23080
  [physics.plasm-ph]} \BibitemShut {NoStop}%
\bibitem [{\citenamefont {Burles}, \citenamefont {Camporeale},\ and\
  \citenamefont {Pezzi}(2026)}]{burles2026neural}%
  \BibitemOpen
  \bibfield  {author} {\bibinfo {author} {\bibfnamefont {S.}~\bibnamefont
  {Burles}}, \bibinfo {author} {\bibfnamefont {E.}~\bibnamefont {Camporeale}},\
  and\ \bibinfo {author} {\bibfnamefont {O.}~\bibnamefont {Pezzi}},\
  }\href@noop {} {\enquote {\bibinfo {title} {A neural operator closure for
  {Landau} damping in electrostatic plasma},}\ } (\bibinfo {year} {2026}),\
  \Eprint {https://arxiv.org/abs/2607.29364} {arXiv:2607.29364
  [physics.plasm-ph]} \BibitemShut {NoStop}%
\bibitem [{\citenamefont {Fried}\ and\ \citenamefont
  {Conte}(1961)}]{fried1961plasma}%
  \BibitemOpen
  \bibfield  {author} {\bibinfo {author} {\bibfnamefont {B.~D.}\ \bibnamefont
  {Fried}}\ and\ \bibinfo {author} {\bibfnamefont {S.~D.}\ \bibnamefont
  {Conte}},\ }\href {https://doi.org/10.1016/c2013-0-12176-9} {\emph {\bibinfo
  {title} {The Plasma Dispersion Function: The {Hilbert} Transform of the
  {Gaussian}}}}\ (\bibinfo  {publisher} {Academic Press},\ \bibinfo {address}
  {New York},\ \bibinfo {year} {1961})\BibitemShut {NoStop}%
\bibitem [{\citenamefont {Cheng}\ and\ \citenamefont
  {Knorr}(1976)}]{cheng1976integration}%
  \BibitemOpen
  \bibfield  {author} {\bibinfo {author} {\bibfnamefont {C.~Z.}\ \bibnamefont
  {Cheng}}\ and\ \bibinfo {author} {\bibfnamefont {G.}~\bibnamefont {Knorr}},\
  }\bibfield  {title} {\enquote {\bibinfo {title} {The integration of the
  {V}lasov equation in configuration space},}\ }\href
  {https://doi.org/10.1016/0021-9991(76)90053-X} {\bibfield  {journal}
  {\bibinfo  {journal} {Journal of Computational Physics}\ }\textbf {\bibinfo
  {volume} {22}},\ \bibinfo {pages} {330--351} (\bibinfo {year}
  {1976})}\BibitemShut {NoStop}%
\bibitem [{\citenamefont {Juno}\ \emph {et~al.}(2018)\citenamefont {Juno},
  \citenamefont {Hakim}, \citenamefont {TenBarge}, \citenamefont {Shi},\ and\
  \citenamefont {Dorland}}]{juno2018discontinuous}%
  \BibitemOpen
  \bibfield  {author} {\bibinfo {author} {\bibfnamefont {J.}~\bibnamefont
  {Juno}}, \bibinfo {author} {\bibfnamefont {A.}~\bibnamefont {Hakim}},
  \bibinfo {author} {\bibfnamefont {J.}~\bibnamefont {TenBarge}}, \bibinfo
  {author} {\bibfnamefont {E.}~\bibnamefont {Shi}},\ and\ \bibinfo {author}
  {\bibfnamefont {W.}~\bibnamefont {Dorland}},\ }\bibfield  {title} {\enquote
  {\bibinfo {title} {Discontinuous {Galerkin} algorithms for fully kinetic
  plasmas},}\ }\href {https://doi.org/10.1016/j.jcp.2017.10.009} {\bibfield
  {journal} {\bibinfo  {journal} {Journal of Computational Physics}\ }\textbf
  {\bibinfo {volume} {353}},\ \bibinfo {pages} {110--147} (\bibinfo {year}
  {2018})}\BibitemShut {NoStop}%
\bibitem [{\citenamefont {Kanda}\ and\ \citenamefont
  {Amano}(2026)}]{kanda2026data}%
  \BibitemOpen
  \bibfield  {author} {\bibinfo {author} {\bibfnamefont {M.}~\bibnamefont
  {Kanda}}\ and\ \bibinfo {author} {\bibfnamefont {T.}~\bibnamefont {Amano}},\
  }\href {https://doi.org/10.5281/zenodo.24718716} {\enquote {\bibinfo {title}
  {Trained closures and simulation data for ``{Linear Response of Machine
  Learning Closures for Vlasov--Poisson System}''},}\ }\bibinfo {howpublished}
  {Zenodo} (\bibinfo {year} {2026}),\ \bibinfo {note} {version 1,
  Dataset}\BibitemShut {NoStop}%
\end{thebibliography}
\end{document}